\documentclass[twocolumn]{aastex702}
\usepackage{mathtools}
\usepackage{CJK}

\newcommand{\dd}{\mathrm{d}}

\begin{document}
\begin{CJK*}{UTF8}{gbsn}

\title{Local Radiation Magnetohydrodynamic Simulations of the Innermost Protoplanetary Disk with Resistivity and Ambipolar Diffusion}
\shorttitle{RMHD Simulations of the Innermost PPD}

\author[orcid=0009-0004-6219-2439]{Shengtang Wang (王盛堂)}
\altaffiliation{Contributed equally to this work.}
\affiliation{Chen-Ning Yang Institute for Advanced Study, Tsinghua University \\
Beijing 100084, China}
\email{wangst.2019@tsinghua.org.cn}

\author[orcid=0009-0006-3518-0808]{Tianhao Li (李天皓)}
\altaffiliation{Contributed equally to this work.}
\affiliation{Chen-Ning Yang Institute for Advanced Study, Tsinghua University \\
Beijing 100084, China}
\email{lth23@mails.tsinghua.edu.cn}

\author[orcid=0000-0001-6906-9549,gname=Xue-Ning,sname=Bai]{Xue-Ning Bai}
\affiliation{Chen-Ning Yang Institute for Advanced Study, Tsinghua University \\
Beijing 100084, China}
\affiliation{Department of Astronomy, Tsinghua University \\
Beijing 100084, China}
\email{xbai@tsinghua.edu.cn}

\author[orcid=0000-0002-7002-939X]{Shoji Mori}
\affiliation{Chen-Ning Yang Institute for Advanced Study, Tsinghua University \\
Beijing 100084, China}
\email{shoji9m@mail.tsinghua.edu.cn}

\author[orcid=0009-0005-0721-5279]{Xinyu Zheng (郑鑫宇)}
\affiliation{Chen-Ning Yang Institute for Advanced Study, Tsinghua University \\
Beijing 100084, China}
\email{zheng-xy20@mails.tsinghua.edu.cn}

\correspondingauthor{Xue-Ning Bai (xbai@tsinghua.edu.cn)}

\begin{abstract}

Protoplanetary disk (PPD) evolution in the innermost region ($\lesssim 1$~AU) is governed by a nonlinear feedback loop between temperature, ionization, and magnetohydrodynamic (MHD) activity. The thermal ionization threshold of alkali metals creates a bistable disk: a hot branch, where the magnetorotational instability (MRI) is active and drives vigorous turbulent heating, and a cold, MRI-suppressed branch where accretion is driven by magnetized wind. This bistability defines the dead zone inner boundary. We present local shearing-box simulations that simultaneously incorporate self-consistent thermodynamic evolution via M1 radiative transfer and non-ideal MHD effects (Ohmic resistivity and ambipolar diffusion), capturing this feedback. We demonstrate that at a given radius and magnetic field strength, the MRI can be sustained only above a threshold surface density, which scales approximately as $\Sigma_{\mathrm{th}} \propto R^{1/2}$. In the cold branch, the disk is laminar and angular momentum transport is dominated by magnetized wind, consistent with previous studies. In the hot branch, MRI turbulence dominates, and we identify a novel vertical ``sandwich'' structure near the threshold, characterized by strong turbulence in the midplane and weak turbulence in the disk surfaces. These results provide a self-consistent characterization of the thermal instability S-curve for the inner PPD and map the parameter space of the dead zone inner boundary. In particular, we find that sustaining the MRI turbulence around a solar-mass star requires accretion rates to exceed $10^{-8}\,M_\odot\,\mathrm{yr}^{-1}$. We also expect that the transition from the cold to the hot branch likely requires gravitational instability as a trigger.
\end{abstract}

\keywords{\uat{Accretion}{14} --- \uat{Magnetohydrodynamics}{1964} --- \uat{Protoplanetary disks}{1300} --- \uat{Radiative transfer}{1335} --- \uat{Magnetic fields}{994}}

\section{Introduction}\label{sec:intro}
The gas dynamics of protoplanetary disks (PPDs) is key to understanding many aspects of planet formation. Particularly important is the level of disk turbulence, as well as disk structure and evolution, which are closely tied to the mechanism of angular momentum transport. The stellar accretion rate provides the primary observational constraint of disk angular momentum transport, where typical Class II disks accrete around $\sim 10^{-8}\,M_\odot\,\mathrm{yr}^{-1}$, with younger disks reaching up to $10^{-4}\,M_\odot\,\mathrm{yr}^{-1}$ during FU Orionis-type outbursts \citep{Hartmann2016,Fischer2023}. However, directly observing angular momentum transport within PPDs remains challenging. Theoretically, angular momentum transport can be mediated by a set of physical processes, including turbulence from a number of hydrodynamic and magnetohydrodynamic (MHD) instabilities, as well as magnetized disk winds. Which of these processes operate and dominate disk angular momentum transport largely depends on disk microphysics, which sets the coupling between gas, magnetic field, and radiation \citep{Bai2026}.

More specifically, the bulk disk is very weakly ionized, which leads to poor coupling between gas and magnetic field and gives rise to the three non-ideal MHD effects, namely, Ohmic resistivity, the Hall effect, and ambipolar diffusion \citep[e.g.,][]{Wardle2007,Bai2011a}. Resistivity dominates in the densest disk regions, ambipolar diffusion dominates in the most tenuous disk regions (disk surface layer and outer regions), and the Hall-dominated regions lie in between. In addition, disk thermodynamics, particularly the heating and cooling processes, control the coupling between gas and radiation and regulate disk temperature. It is expected that the bulk disk temperature is set by stellar irradiation, except for the very inner disk region, where effective viscous heating can dominate as long as the disk is sufficiently turbulent. Accordingly, the disk physics is far from being homogeneous, and can generally be
divided into three radial zones. The innermost region ($\lesssim 1$~AU) is dominated by effective viscous heating, and is sufficiently warm to sustain thermal ionization of alkali metals to attain nearly ideal MHD conditions \citep[e.g.,][]{Fromang2002}. The remaining are the inner and outer disks, both of which are heated by stellar irradiation and are subject to strong non-ideal MHD effects.

Recent studies of PPDs primarily focus on the disk inner and outer regions under the influence of strong non-ideal MHD effects. The most significant finding is that the magnetorotational instability (MRI) \citep{Balbus1991} can be strongly suppressed or damped by Ohmic resistivity \citep{Gammie1996} and ambipolar diffusion \citep{BaiStone2011}, making the inner disk largely laminar \citep{BaiStone2013b,Gressel2015} (conventionally known as the ``dead zone'') and the outer disk weakly turbulent \citep{Simon2013}. Instead, angular momentum transport is primarily driven by magnetized disk winds \citep{Bai2017,Lesur2021,CuiBai2021}. This requires the disk to be threaded by an external poloidal magnetic field (as is naturally inherited from the star formation process), a key element in studying physical processes in PPDs. In addition, the disk can be subject to hydrodynamic instabilities such as the vertical shear instability \citep{LyraUmurhan2019}, though the resulting turbulence is generally subdominant.

This work focuses on the gas dynamics of the innermost region of the disk. This is the region where most of the known exoplanet population is found, yet it is also the region where the physics is the richest and most complex.
The existence of this region relies on a positive feedback loop: at a sufficiently high temperature ($\gtrsim 10^3$~K), thermal ionization of alkali metals brings the gas to near-ideal MHD conditions. This activates the MRI, making this region strongly turbulent. The resulting effective viscous dissipation serves as the dominant heating mechanism that potentially sustains the disk temperature. On the other hand, without a sufficiently high temperature to start with, the lack of thermal ionization makes the gas poorly coupled to the magnetic field. Accordingly, the MRI, and hence the effective viscous heating, becomes suppressed. While there can still be Joule heating, it is generally found to be ineffective \citep{ShojiMori2019,BethuneLatter2020}.
In this sense, this region of the disk is thermally unstable and can likely be captured by an S-curve (the surface density--accretion rate relation).
This thermal instability, distinct from the classical opacity-transition instability (e.g., \citealt{Hirose2015}), is among the leading explanations for the episodic accretion outbursts observed in FU Orionis-type stars \citep{Zhu2010,Audard2014,Cecil2026}.

The transition from the MRI-turbulent innermost region to the largely laminar disk inner region is known as the ``dead zone inner boundary'' (DZIB). It is conceivable that the abrupt transition in physical processes (and hence a mismatch in angular momentum transport) across this transition must lead to a certain form of substructure formation, making this region a favorable location for forming and/or trapping planets \citep[e.g.,][]{ChatterjeeTan2014}. Major effort has been devoted to modeling its structure and dynamics. Early models \citep{Latter2012} and simulations \citep{Lyra2012,Faure2014,Faure2015,Flock2017} mainly considered the effect of resistivity transition. These works generally revealed the rich dynamics of the innermost disk, particularly vortex generation and variability of the DZIB. More recently, \citet{Iwasaki2024} and \citet{Roberts2026} performed non-ideal MHD simulations combining Ohmic resistivity and ambipolar diffusion with simplified thermodynamics (locally isothermal or linear cooling). By further incorporating net poloidal magnetic flux threading the disk and resolving the MRI turbulence, these studies started to provide a comprehensive view of complex physics across the DZIB, although their results do not yet converge toward a consistent picture. \citet{Cecil2026} used radiative hydrodynamics with a prescribed $\alpha$-viscosity scaled to non-ideal MHD diffusivities, capturing the modes of recurring accretion bursts.
However, these studies either simplify the thermal physics or parameterize angular momentum transport, leaving the self-consistent coupling between thermodynamics and non-ideal MHD unexplored, which is essential for capturing the thermal instability and the S-curve.

Given the substantial physical complexity, in this paper, we choose to use local shearing-box simulations coupling M1 radiative transfer with non-ideal MHD (Ohmic resistivity and ambipolar diffusion). This approach circumvents complications associated with global evolution by focusing on local dynamics, allowing us to self-consistently capture the nonlinear feedback loop between temperature, ionization state, and MHD activity.
With this approach, we are able to map the bistable branches onto the S-curve and show that the MRI is sustainable only above a threshold surface density (and hence accretion rate) that scales with radius and magnetic field strength. It also allows us to analyze the disk properties, especially the mechanisms governing angular momentum transport across different disk radii, surface densities, and magnetic field strengths. In this study, we include two of the three non-ideal effects, Ohmic resistivity and ambipolar diffusion. The Hall effect, which can further introduce polarity dependence on the net poloidal field, will be explored in a future publication.

This paper is organized as follows. Section~\ref{sec:method} describes the physical model, chemical network, and diagnostic quantities. Section~\ref{sec:fiducial} presents our fiducial results, demonstrating the S-curve and the associated bistable accretion states. Section~\ref{sec:para} explores parameter dependencies on radius, surface density, and magnetic field strength. Section~\ref{sec:scurve} presents the analysis of the S-curve, and we summarize in Section~\ref{sec:summary}.

\section{Method}\label{sec:method}

\subsection{Governing Equations}

We conduct three-dimensional (3D) numerical simulations using the Athena++ MHD code \citep{2020ApJS..249....4S} supplemented by a two-moment radiation transport module based on M1 closure with reduced speed of light \citep{Wang} to investigate gas dynamics in the innermost PPDs.
We adopt the local shearing-sheet approximation \citep{1965MNRAS.130..125G,HGB1995} throughout this study, formulating the non-ideal radiation MHD equations in Cartesian coordinates. This frame corotates with the local Keplerian angular velocity $\Omega_{\mathrm{K}}$ at a fiducial radius $R$, which is at the center of the local shearing box. The unit vectors $\hat{x}$, $\hat{y}$, and $\hat{z}$ denote the radial, azimuthal, and vertical directions, respectively. Since the gas thermal emission and stellar irradiation are well separated in frequency, we adopt a two-group radiation scheme: the stellar irradiation is treated as a fixed heating source, while the gas thermal emission is evolved via the M1 approach.

Mass conservation of the gas is described by the continuity equation:
\begin{equation}
    \partial_t\rho+\nabla\cdot\left(\rho\boldsymbol{u}\right) = 0,
\end{equation}
where $\rho$ denotes the gas density and $\boldsymbol{u}$ the gas velocity vector. The momentum equation reads
\begin{equation}\label{equ:mom}
\begin{aligned}
    \partial_t \left(\rho\boldsymbol{u}\right)&+\nabla\cdot \left(\rho\boldsymbol{u}\boldsymbol{u} + \mathbb T\right) \\
    &= -2\rho\boldsymbol{\Omega}_{\mathrm{K}}\times\boldsymbol{u}+2\rho q\Omega^2_{\mathrm{K}}x\hat{x} -\rho\Omega_{\mathrm{K}}^2 z\hat{z} + \boldsymbol{G},
\end{aligned}
\end{equation}
where $\mathbb T$ is the stress tensor. It is composed of gas pressure, magnetic pressure, and magnetic tension:
\begin{equation}
    \mathbb T = \left(P+\frac{B^2}{2}\right)\mathbb I -\boldsymbol{B} \boldsymbol{B},
\end{equation}
where $\mathbb I$ is the identity tensor, $P$ is the gas pressure, and $\boldsymbol{B}$ is the magnetic field (with the magnetic permeability normalized to unity). With $\boldsymbol\Omega_{\mathrm{K}}\coloneqq\Omega_{\mathrm{K}}\hat{z}$, the terms on the right-hand side of Equation~\eqref{equ:mom} represent the Coriolis force, the radial tidal force, the vertical component of stellar gravity, and the radiation force ($\boldsymbol{G}$), respectively. The shear parameter is defined as $q\coloneqq-\mathrm{d}\ln\Omega/\mathrm{d}\ln R$, taking the value $q={3}/{2}$ for a Keplerian disk. Throughout, we decompose the velocity as $\boldsymbol{u}=\boldsymbol{u}_{\mathrm{sh}}+\boldsymbol{v}$, with $\boldsymbol{u}_{\mathrm{sh}}=-q\Omega_{\mathrm{K}}x\hat{y}$ the background Keplerian shear; the MHD equations are written in terms of the total velocity $\boldsymbol{u}$, while stresses and velocity profiles are expressed in terms of $\boldsymbol{v}$.

The induction equation for the magnetic field reads
\begin{equation} \label{equ:ind}
    \partial_t \boldsymbol{B} = \nabla \times ( \boldsymbol{u} \times \boldsymbol{B}) -\nabla\times\boldsymbol{E}',
\end{equation}
where
\begin{equation}
    \boldsymbol{E}'\coloneqq \eta_O\boldsymbol{J}+\eta_H(\boldsymbol{J} \times \hat{B}) + \eta_A\boldsymbol{J}_{\perp}
\end{equation}
is the electric field measured in the frame of the bulk fluid (i.e., the neutral component), and $\eta_O$, $\eta_H$, and $\eta_A$ are the Ohmic, Hall, and ambipolar diffusivities, respectively. Here, $\boldsymbol{J} = \nabla \times \boldsymbol{B}$ is the current density, $\hat{B} = \boldsymbol{B}/\lvert\boldsymbol{B}\rvert$ is the unit vector along the magnetic field, and $\boldsymbol{J}_\perp$ is the current component perpendicular to $\boldsymbol{B}$.

Energy conservation reads
\begin{equation}\label{equ:energy}
\begin{aligned}
    \partial_t \varepsilon &+\nabla\cdot\left[\varepsilon\boldsymbol{u}+\left(-\boldsymbol{B} \boldsymbol{B}+\left(P+\dfrac{B^2}{2}\right)\mathbb I\right)
    \cdot\boldsymbol{u}+\boldsymbol{S}\right] \\
    &\quad =-\rho\Omega_{\mathrm{K}}^2z u_z+2q\Omega^2_{\mathrm{K}}x\rho\,u_x+q_{\mathrm{irr}}+cG^0,
\end{aligned}
\end{equation}
where $\boldsymbol{S}\coloneqq \boldsymbol{E}'\times \boldsymbol{B}$ denotes the non-ideal Poynting flux, and
\begin{equation}
    \varepsilon = E_g+\frac{1}{2}\rho u^2+\frac{B^2}{2}
\end{equation}
is the total MHD energy density. Here, $E_g = {P}/(\gamma-1)$ is the gas internal energy, with $\gamma$ denoting the adiabatic index (fixed at $5/3$ in this study). The terms on the right-hand side of Equation~\eqref{equ:energy} represent the work done by vertical gravity, the work done by the radial tidal force, irradiation heating, and the energy exchange between gas and radiation (where $c$ is the speed of light). Note that although not explicitly present in the energy equation, the non-ideal diffusivities induce gas heating via Joule dissipation (in the form of the divergence of the Poynting flux), with the heating rate given by:
\begin{equation}
    q_{\mathrm{Joule}} = \boldsymbol{J} \cdot \boldsymbol{E}'= \eta_OJ^2+\eta_AJ_\perp^2.
\end{equation}

Gas thermal radiation is treated under the gray approximation and is evolved according to the following moment equations:
\begin{eqnarray}
\frac{1}{\hat{c}}\partial_tE_r+\nabla\cdot\left(\frac{\boldsymbol{F}_r}{c}\right) & =  -G^0 ,\label{equ:radE}\\
\frac{1}{\hat{c}}\partial_t\left(\frac{\boldsymbol{F}_r}{c}\right) + \nabla\cdot\mathbb P_r & =  -\boldsymbol{G},
\end{eqnarray}
where $E_r$, $\boldsymbol{F}_r$, and $\mathbb P_r$ denote the radiation energy density, radiation flux, and radiation pressure tensor, respectively. Here, $\hat{c}$ is the reduced speed of light, which is discussed in Section~\ref{sec:method:setup:rsla}. We adopt the M1 closure for the radiation pressure tensor:
\begin{equation}
    \mathbb P_r = E_r\left(\frac{1-\xi}{2}\mathbb I + \frac{3\xi-1}{2}\hat{n}\hat{n}\right),
\end{equation}
where $\hat{n}\coloneqq{\boldsymbol{F}_r}/{\lvert \boldsymbol{F}_r \rvert}$ is the unit vector of the radiation flux, and the dimensionless factor $\xi$ is given by
\begin{equation}\label{equ:xi:f}
    \xi = \frac{3+4f^2}{5+2\sqrt{4-3f^2}}=\frac{5-2\sqrt{4-3f^2}}{3},
\end{equation}
where $f\coloneqq\lvert{\boldsymbol{F}_r}\rvert/{cE_r}$ is the reduced flux.

The terms $G^0$ and $\boldsymbol{G}$ denote the gas-radiation interaction terms, which also appear in the MHD equations \eqref{equ:mom} and \eqref{equ:energy}. In the frame comoving with the gas (hereafter the comoving frame), the interaction terms $(G^0_{\mathrm{cf}},\boldsymbol{G}_{\mathrm{cf}})$ take the form
\begin{equation}
    G^0_{\mathrm{cf}} = \kappa_{\mathrm{P}}(E_{r,\mathrm{cf}}-aT_{\mathrm{cf}}^4),\quad \boldsymbol{G}_{\mathrm{cf}} = \kappa_{\mathrm{R}}{\boldsymbol{F}_{r,\mathrm{cf}}}/{c}.
\end{equation}
Here, the subscript ``cf'' denotes quantities measured in the comoving frame, $T_{\mathrm{cf}} = {\mu P_{\mathrm{cf}}}/{R_g\rho_{\mathrm{cf}}}$ is the gas temperature, $\mu$ is the mean molecular mass (fixed to $2.34$ in this work), $R_g$ is the ideal gas constant, $a$ is the radiation constant, and $\kappa_{\mathrm{P}}$ and $\kappa_{\mathrm{R}}$ represent the Planck mean and Rosseland mean opacities, respectively. Given that we consider a non-relativistic problem, we assume the gas temperature to be invariant under a Lorentz transformation, i.e., $T_{\mathrm{cf}}=T$. Subsequently, the lab-frame interaction terms $(G^0, \boldsymbol{G})$ are derived via Lorentz transformation (see \citealp{Wang} for a detailed derivation).

As stated earlier, the radiation field is decomposed into thermal emission from the gas and irradiation from the central star. We treat stellar irradiation simply as a heating source term $q_\mathrm{irr}$ in Equation~\eqref{equ:energy}, adopting a method similar to that used in \citet{ShojiMori2019}:
\begin{equation}
    q_\mathrm{irr}=F_\odot\langle \rho\rangle\kappa_{\mathrm{irr}}\left[\exp{\left(-\frac{\tau_{\mathrm{irr}}^{\mathrm{top}}}{\mu_{\mathrm{irr}}}\right)}+\exp{\left(-\frac{\tau_{\mathrm{irr}}^{\mathrm{bot}}}{\mu_{\mathrm{irr}}}\right)}\right]\label{equ:q_irr},
\end{equation}
where $F_\odot={L_\odot}/{8\pi R^2}$ is the incident irradiation flux at radius $R$, assuming the central star is a point source with solar luminosity $L_\odot=3.848\times 10^{33}\,\mathrm{erg\,s^{-1}}$. Here, $\langle \rho\rangle$ represents the horizontally averaged density at height $z$, $\kappa_{\mathrm{irr}}$ is the opacity at the irradiation temperature, and $\tau_{\mathrm{irr}}^{\mathrm{top}}$ and $\tau_{\mathrm{irr}}^{\mathrm{bot}}$ are the corresponding optical depths measured from the top and bottom boundaries of the domain down to height $z$. The parameter $\mu_{\mathrm{irr}}=0.03$ is the cosine of the angle between the irradiation flux and the disk surface normal. Detailed descriptions of the calculation of $\tau_{\mathrm{irr}}$ are provided in Section~\ref{sec:method:setup:diffandopa}.

\subsection{Simulation Setup} \label{sec:method:setup}

\subsubsection{Initial Conditions} \label{sec:method:setup:ic}
In the shearing-box approximation, the initial velocity profile is set to a Keplerian shearing flow, $\boldsymbol{u}_{\mathrm{sh}} = -q\Omega_{\mathrm{K}}x\hat{y}$, throughout the domain. The initial magnetic field is a uniform vertical field, $\boldsymbol{B}= B_{z0}\hat{z}$. The magnetic field strength is characterized by the dimensionless plasma beta parameter, $\beta_m\coloneqq{2P_0}/{B_{z0}^2}$. The local plasma beta is $\beta\equiv2P/B^2$, so $\beta_m$ is its initial midplane value. To explore the dependence of disk dynamics on the magnetic field strength, we perform a series of simulations with $\beta_m=10^4$ and $10^5$.

The gas is initially isothermal with a temperature $T_0$, defining an initial isothermal sound speed $c_s\coloneqq\sqrt{{P}/{\rho}}$. Neglecting the radiation-matter interaction term in Equation~\eqref{equ:mom}, the steady-state density profile yields a Gaussian distribution: $\rho=\rho_0\exp(-{z^2}/{2H_0^2})$, where $H_0\coloneqq{c_s}/{\Omega_{\mathrm{K}}}$ is the initial vertical scale height. We initialize the disk according to this Gaussian profile for a given $T_0$.

We impose three constraints on the initial radiation field to ensure self-consistency: (1) the radiation field is isotropic in the gas comoving frame; (2) radiation is in thermal equilibrium with the gas at $x=0$; (3) the radial gradient of the radial component of the radiation pressure tensor vanishes ($\partial_x\mathbb P_{r,xx} =0$). Combining these constraints with the M1 closure relation (Equation~\ref{equ:xi:f}), the initial radiation field is derived as:
\begin{eqnarray}
    E_r&=&\frac{2}{3}\frac{1}{1-\xi}aT_0^4, \\
    \boldsymbol{F}_r&=&\frac{2}{3}\frac{1}{1-\xi}aT_0^4\frac{4\boldsymbol{u}_{\mathrm{sh}}}{3+\beta_{u,0}^2},
\end{eqnarray}
where $\beta_{u,0}\equiv\lvert\boldsymbol{u}_{\mathrm{sh}}\rvert/c$ is the initial shear speed in units of $c$ (not to be confused with the plasma beta $\beta$ or $\beta_m$). The factor $\xi$ is evaluated using $f = {4\beta_{u,0}}/({3+\beta_{u,0}^2})$ via Equation~\eqref{equ:xi:f}, yielding $\xi = (1+3\beta_{u,0}^2)/(3+\beta_{u,0}^2)$. We note that the third condition ($\partial_x\mathbb P_{r,xx} =0$) is enforced for strict mathematical consistency of the initial state; however, relaxing this constraint is physically acceptable given that gas pressure dominates radiation pressure in our PPD simulations.

\subsubsection{Hot Starts versus Cold Starts}

To investigate the potential thermal instability of the gas in the innermost regions of protoplanetary disks, we adopt two distinct classes of initial thermal conditions: hot starts and cold starts, with initial temperatures fixed at $1500\,\mathrm{K}$ and $300\,\mathrm{K}$, respectively. These values deliberately straddle the critical ionization threshold of alkali metals (typically $\sim 1000\,\mathrm{K}$). Above this threshold, magnetic diffusivities decrease significantly, enabling strong coupling between the magnetic field and the gas. This allows the MRI to develop, and the resulting turbulence can potentially generate sufficient heating to sustain the disk in the high-temperature state (the hot branch), provided the disk is sufficiently optically thick. In contrast, at $300\,\mathrm{K}$, the gas is weakly ionized, and high magnetic diffusivities rapidly quench the MRI (the cold branch).

For hot-start runs,
as radiation can quickly cool the disk before the MRI has time to develop,
we introduce an initialization phase with a duration of $t_{\mathrm{rts}}=90/\Omega_{\mathrm{K}}$ (an empirical timescale sufficient for MRI saturation). During this phase, radiation and non-ideal MHD effects are artificially disabled, allowing the MRI to grow in an isothermal environment. At $t=t_{\mathrm{rts}}$, these physical effects are restored,
which is intended to ensure that the hot-start simulations begin from a fully saturated turbulent state, which can then either self-sustain the high-temperature state or cool down to a cold, MRI-quenched state depending on physical conditions.

\subsubsection{Boundary Conditions}

We apply the standard periodic boundary conditions in the azimuthal ($y$) direction and shearing-periodic boundary conditions in the radial ($x$) direction in Athena++.
The detailed derivation and implementation for the radiation subsystem are provided in Appendix~\ref{sec:bcsr}. For convenience, we denote the simulation domain as $[L_x^-,L_x^+]\times[L_y^-,L_y^+]\times[L_z^-,L_z^+]$, where $L_z^-$ and $L_z^+$ are the lower and upper vertical boundaries, respectively.

Stratified outflow boundary conditions are applied at the vertical ($z$) boundaries to prevent artificial gas accumulation at the domain surfaces. The temperature in the ghost cells is set equal to that in the adjacent physical cells, while the density is extrapolated assuming hydrostatic equilibrium: $\rho(x,y,z)=\rho(x,y, L_z^\pm)\exp[-\mu\Omega_{\mathrm{K}}^2(z^2-{L_z^\pm}^2)/{2R_gT(x,y, L_z^\pm)}]$. For the velocity, the radial ($x$) and azimuthal ($y$) components are taken from the adjacent physical cells; for the vertical ($z$) component, only outflow-directed values are taken, while inflow-directed components are set to zero to prevent gas infall. For the magnetic field, the $x$- and $z$-components are copied from the adjacent cells, while the $y$-component is scaled with the extrapolated density to maintain a constant ratio: $B_y(x,y,z)/\rho(x,y,z)=B_y(x,y, L_z^\pm)/\rho(x,y, L_z^\pm)$.

For the radiation subsystem, the radiation energy density and the $x$- and $y$-components of the radiation flux are copied from the adjacent physical cells. The vertical radiation flux is prescribed as:
\begin{equation}
    F_{r,z}(x,y,z)=\pm E_r(x,y, L_z^\pm)cf_{\mathrm{B}},\quad (t\geqslant t_{\mathrm{rts}})
\end{equation}
where $f_{\mathrm{B}}$ is a constant dimensionless factor fixed as ${2}\sqrt{3}/{5}$ in this work. The rationale for this specific value of $f_{\mathrm{B}}$ is detailed in \citet{Wang}.

\subsubsection{Diffusivities and Opacities}
\label{sec:method:setup:diffandopa}

The coupling between gas and magnetic fields is characterized by non-ideal MHD effects and quantified by the corresponding magnetic diffusivities, which are set by ionization chemistry. Usually, except in the uppermost disk layers \citep[e.g.,][]{Wang2019}, the ionization-recombination timescale is much shorter than the dynamical timescale in PPDs \citep{Bai2011a}. We therefore employ a precomputed diffusivity lookup table based on the model proposed by X. Zheng, X.-N. Bai, and N. van der Marel
(in preparation), which combines the complex non-thermal ionization network from \citet{BaiGoodman2009} with updated reaction rates from the most recent UMIST database (\citealp{Millar2024}) and the thermal ionization network of \citet{Desch2015}. The calculation assumes molecular-cloud-like initial abundances for common species \citep{Cleeves2016} and solar abundances for the alkali metals \citep{Desch2015}, and a single-sized $0.1\,\mu\mathrm{m}$ grain with a mass fraction of $10^{-4}$ (so that the total grain surface area approximately matches the typical outcome of dust-coagulation calculations \citealp{Birnstiel2011}). The table provides the magnetic diffusivities as a function of density, temperature, and ionization rates, assuming $\eta_O\propto B^0, \eta_H\propto B^1$, and $\eta_A\propto B^2$, which are found to be applicable under typical disk conditions \citep{XuBai2016}.

To estimate the ionization rate, we follow the framework of \citet{BaiStone2013b}: the ionization sources comprise four parts: cosmic rays (CR), stellar X-rays, short-lived radionuclides, and stellar far-ultraviolet (FUV). The first three primarily act on hydrogen atoms and add up to form the input ionization rate for the diffusivity table. Among them, the CR and X-ray ionization rates are estimated based
on the cumulative column density.
To calculate this, the horizontally averaged density $\left<\rho\right>$ is integrated along the vertical ($z$) direction from the top and bottom boundaries:
\begin{equation}
    \Sigma_{\mathrm{top}}(z) = \int_z^{L_z^+} \left<\rho(\zeta)\right> \dd\zeta, \ \Sigma_{\mathrm{bot}}(z) = \int_{L_z^-}^z \left<\rho(\zeta)\right> \dd\zeta.
\end{equation}

For the CR ionization rate, we adopt the standard prescription \citep{1981PASJ...33..617U}:
\begin{equation}
    \zeta_{\mathrm{CR}}^{\mathrm{eff}}=L_{\mathrm{CR}}\sum_{i\in\{\mathrm{top},\mathrm{bot}\}}\!\exp\!\left(-\frac{\Sigma_i}{96\,\mathrm{g\,cm^{-2}}}\right),
\end{equation}
where $L_{\mathrm{CR}}=1.0\times10^{-17}\,\mathrm{s}^{-1}$. The actual CR propagation should follow magnetic field lines \citep{FujiiKimura2022}, but we also note that CR ionization plays a relatively insignificant role for our problem, and we do not pursue more complex approaches to estimate $\zeta_{\mathrm{CR}}^{\mathrm{eff}}$.
For X-rays, we adopt the fitting formula of \citet{BaiGoodman2009}, assuming an X-ray temperature of 5 keV based on the calculation results of \citet{1999ApJ...518..848I}:
\begin{equation}
\begin{aligned}
    \zeta_X^{\mathrm{eff}}&=\frac{L_{X,30}}{R_{\mathrm{AU}}^{2.2}}\sum_{i\in\{\mathrm{top},\mathrm{bot}\}}\!\Bigl[4.0\times10^{-11}\mathrm{e}^{-(N_H^{i}/N_1)^{0.5}}\\
    &\qquad+2.0\times10^{-14}\mathrm{e}^{-(N_H^{i}/N_2)^{0.7}}\Bigr]\,\mathrm{s}^{-1},
\end{aligned}
\end{equation}
where $L_{X,30}$ is the stellar X-ray luminosity in units of $10^{30}\,\mathrm{erg\,s^{-1}}$, $R_{\mathrm{AU}}$ is the radius in AU, $N_H^{i}$ ($i\in\{\mathrm{top},\mathrm{bot}\}$) is the cumulative hydrogen nucleus column density from the corresponding side, $N_1$ is the X-ray absorption column density, and $N_2$ is the scattering column density. At 5 keV, $N_1=3.0\times 10^{21}\,\mathrm{cm}^{-2}$ and $N_2=1.0\times10^{24}\,\mathrm{cm}^{-2}$. We simply adopt $L_{X,30}=1$.
Ionization by short-lived radionuclides is fixed at $10^{-19}\,\mathrm{s}^{-1}$, corresponding to the ionization rate due to $^{26}\mathrm{Al}$ decay at a typical disk age of 3 Myr.

For FUV ionization, we follow the standard prescription motivated by \citet{PerezBeckerChiang2011} to use a critical column density of $\Sigma_{\mathrm{FUV}} = 0.03\,\mathrm{g\,cm^{-2}}$ for FUV penetration.\footnote{This value is the effective vertical penetration depth as adopted from \citet{PerezBeckerChiang2011}, which assumed a larger $\mu_{\mathrm{irr}}$ when converting radial column to vertical column than for stellar irradiation (see Equation~\ref{equ:q_irr}). Moreover, FUV heating is not included in our simulations. Although such choices reflect the intrinsic uncertainties in modeling global geometry in a local framework, we do acknowledge an internal inconsistency in our simulation setup, where our choice of $\mu_{\mathrm{irr}}$ makes the penetration of stellar irradiation smaller than that of FUV. Nevertheless, as the disk physical state is primarily controlled by internal turbulent heating, this choice does not significantly impact the main results of this paper.} In regions where either $\Sigma_{\mathrm{top}}(z) < \Sigma_{\mathrm{FUV}}$ or $\Sigma_{\mathrm{bot}}(z) < \Sigma_{\mathrm{FUV}}$, the gas is assumed to be efficiently ionized by FUV photons, with the ionization fraction manually set at $f_{\mathrm{ion}} = 3 \times 10^{-5}$ (due to the ionization of atomic carbon and sulfur), from which the magnetic diffusivity can be directly calculated.
The transition between the diffusivity prescriptions of the FUV layer and the disk interior (from the table) is interpolated by a weighted average across $\Sigma_{\mathrm{FUV}}$.

In the present simulation, radiation is decomposed into two frequency-separated components: stellar irradiation and gas thermal radiation. We adopt a constant opacity $\kappa_{\mathrm{irr}} = 5\,\mathrm{cm^2\,g^{-1}}$ for stellar irradiation. Correspondingly, the irradiation optical depth (as defined in Equation~\ref{equ:q_irr}) simplifies to $\tau_{\mathrm{irr}}^{\mathrm{top},\mathrm{bot}} = \kappa_{\mathrm{irr}} \Sigma_{\mathrm{top,bot}}(z)$. Notably, the specific value of $\kappa_{\mathrm{irr}}$ does not significantly influence the overall disk thermal structure, because irradiation heating is entirely deposited within thin surface layers regardless of the exact opacity value. In contrast, the opacity for gas thermal radiation is strongly dependent on temperature and density.
We adopt the opacity fitting formulas presented in \citet{opa} to precompute Planck and Rosseland mean opacities at discrete grid points of density and temperature. The opacity model follows the dust model described in \citet{opa}, assuming a dust-to-gas mass ratio of $1\%$, and consisting of ice, organics, troilite, silicates, and iron, with a modified MRN grain-size distribution \citep[see][]{Mathis1977,Pollack1985} up to $\sim 5\,\mu\mathrm{m}$.\footnote{Admittedly, the adopted opacity model is not consistent with the chemistry model in the assumed dust size and abundances. This does not qualitatively affect our results and will be improved in the future.} For reference, the Rosseland mean opacity of our precomputed table at $T=1000$~K is $\kappa_{\mathrm{R}}\approx 3\,\mathrm{cm^2\,g^{-1}}$ for $\rho\gtrsim 10^{-12}\,\mathrm{g\,cm^{-3}}$ (see Figure~2 of \citealt{opa}). Using this lookup table, we interpolate opacities for every cell at each timestep.

\subsection{Diagnostics}\label{sec:diagn}

For any physical quantity $Q$ of interest, we define the time average over an interval $[t_{\mathrm{start}}, t_{\mathrm{start}}+\Delta t]$ as
\begin{equation}
    \overline{Q}(t_{\mathrm{start}}) = \frac{1}{\Delta t}\int_{t_{\mathrm{start}}}^{t_{\mathrm{start}}+\Delta t} Q(t) \dd t.
\end{equation}
For the fully MRI-turbulent state, time-averaged quantities presented in this paper (profiles, figures, and tables) are computed over about the last three dynamo cycles ($\Omega\Delta t=180$, i.e., $\approx 29$ orbits) if not otherwise specified.
We next define the horizontal ($x$-$y$) average at vertical position $z$ as:
\begin{equation}
    \left<Q(z)\right> \coloneqq \frac{1}{L_x L_y} \int_{L_x^-}^{L_x^+} \int_{L_y^-}^{L_y^+} Q(x,y,z) \dd x \dd y,
\end{equation}
where $L_x$ and $L_y$ are the radial and azimuthal sizes of the shearing box, respectively.
To mitigate more extreme fluctuations at low-density regions, mean shear-subtracted velocity and mean temperature are estimated as $\langle{\boldsymbol{v}}\rangle\equiv\langle{\rho\boldsymbol{v}}\rangle/\langle{\rho}\rangle$, and $\langle{T}(z)\rangle\equiv\langle{P}(z)\rangle/\langle{\rho}(z)\rangle$. For the time-averaged vertical profiles presented in the figures and tables, the temperature is computed as the ratio of the time-averaged profiles, $\overline{T}(z)=\overline{\langle P\rangle}(z)/\overline{\langle \rho\rangle}(z)$, which further suppresses transient dilute filaments in the low-density surface layers.
Often we use midplane quantities to characterize the conditions in the bulk disk, and define the midplane average as:
\begin{equation}
    Q_{\mathrm{mid}} = \frac{1}{2H_{\mathrm{mid}}} \int_{-H_{\mathrm{mid}}}^{+H_{\mathrm{mid}}} \left<Q(z)\right> \dd z,
\end{equation}
where $H_{\mathrm{mid}}$ is the half-thickness of the midplane region. For hot-start simulations that sustain a hot steady state, we set $H_{\mathrm{mid}}=2H_0$ (chosen to cover the main turbulent region of the disk). For the cold branch, where heating is negligible in the midplane, we expect the midplane to be nearly isothermal. As will be shown later, cold-start and failed hot-start runs cool toward the equilibrium temperature on timescales much longer than our simulation time. Thus, for these cases, we calculate the midplane temperature as the minimum value of $\left<T(z)\right>$ within $|z|\le 2H_0$.

We analyze angular momentum transport in our simulations as a key characteristic of accretion disks. Radial angular momentum transport consists of two components: turbulent Reynolds stress (subscript ``Rey'') and magnetic Maxwell stress (subscript ``Max''), calculated as:
\begin{equation}
    T_{r\varphi} = T_{r\varphi}^{\mathrm{Rey}} + T_{r\varphi}^{\mathrm{Max}} = \left<\rho v_x v_y\right> + \left<-B_x B_y\right>, \label{eq:angular_momentum_stress}
\end{equation}
where $\boldsymbol{v}$ is the shear-subtracted velocity defined in Section~\ref{sec:method}. We characterize the efficiency of radial angular momentum transport using the dimensionless $\alpha$ parameter \citep{Shakura1973}. We define volume-averaged $\alpha$ parameters:
\begin{equation}
    \begin{aligned}
    \alpha_{\mathrm{Rey}} &\coloneqq \frac{\int_{z_{\mathrm{FUV}}^-}^{z_{\mathrm{FUV}}^+} \left<\rho v_x v_y\right> \dd z}{\int_{z_{\mathrm{FUV}}^-}^{z_{\mathrm{FUV}}^+} \left<P\right> \dd z}, \\
    \alpha_{\mathrm{Max}} &\coloneqq \frac{\int_{z_{\mathrm{FUV}}^-}^{z_{\mathrm{FUV}}^+} \left<-B_x B_y\right> \dd z}{\int_{z_{\mathrm{FUV}}^-}^{z_{\mathrm{FUV}}^+} \left<P\right> \dd z},
    \end{aligned}
\end{equation}
where $z_{\mathrm{FUV}}^{\pm}$ denote the heights of the FUV ionization fronts, i.e., where $\Sigma_{\mathrm{top,bot}}=\Sigma_{\mathrm{FUV}}$ (Section~\ref{sec:method:setup:diffandopa}). The same convention applies to the wind stress of Equation~\eqref{eq:disk_wind_stress} and to all tabulated $\alpha$ parameters (Tables~\ref{tab:paras:hot}--\ref{tab:paras:cold} and Figure~\ref{fig:betaz}).
For easier comparison with previous studies using an isothermal equation of state, we define an equivalent average sound speed:
\begin{equation}
    c_{s,\mathrm{ave}} \coloneqq \sqrt{\frac{1}{\Sigma} \int_{L_z^-}^{L_z^+} \left<P\right> \dd z},
\end{equation}
where $\Sigma$ is the disk surface density. This allows us to rewrite $\int_{L_z^-}^{L_z^+} \left<P\right> \dd z$ in a more intuitive form $c_{s,\mathrm{ave}}^2 \Sigma$.

Angular momentum can also be transported vertically via disk winds. Wind stress quantifies the angular momentum loss across the vertical boundaries. In principle, it encompasses contributions from both Reynolds and Maxwell stresses, but only the Maxwell component drives excess angular momentum removal from the disk. We thus define the disk wind stress as:
\begin{equation}
\begin{aligned}
    T_{z\varphi} &\coloneqq \left<-B_z B_y\right>|_{L_z^+} - \left<-B_z B_y\right>|_{L_z^-} \\
    &\approx \left| \left<-B_z B_y\right>|_{L_z^+} \right| + \left| \left<-B_z B_y\right>|_{L_z^-} \right|, \label{eq:disk_wind_stress}
\end{aligned}
\end{equation}
where $\left<-B_z B_y\right>|_{L_z^\pm}$ denotes the horizontally averaged Maxwell stress (vertical-azimuthal component) at the upper and lower boundaries. In this expression, we use the sum of absolute values of the boundary values to approximate their difference. This approximation is necessary because, like other shearing-box simulations, our results exhibit symmetry artifacts (as detailed in Section~\ref{sec:cold:start}; \citealt{BaiStone2013b}). Thus, the calculated $T_{z\varphi}$ should be interpreted as the wind stress with the maximum efficiency. We note that there is no universal convention for the measurement location of $T_{z\varphi}$ in the literature. We measure it at the FUV ionization fronts, where the disk wind is launched; for runs in which the front is not resolved, we instead evaluate the stress at the vertical boundaries of the computational domain.

The mass accretion rate can be derived by vertically integrating the angular momentum transport equation, leading to an approximate relationship with the $\alpha$ parameters and disk wind stress $T_{z\varphi}$ \citep{BaiStone2013b}:
\begin{equation}
    \dot{M}_{\mathrm{acc}} \approx \frac{2\pi}{\Omega_{\mathrm{K}}} \left( \overline{\alpha}_{\mathrm{Rey}} + \overline{\alpha}_{\mathrm{Max}} \right) c_{s,\mathrm{ave}}^2 \Sigma + \frac{4\pi}{\Omega_{\mathrm{K}}} R \overline{T}_{{z\varphi}}, \label{eq:accretion_rate_raw}
\end{equation}
where $R$ is the fiducial radius of the shearing box. To quantify the relative contributions of radial angular momentum transport and wind stress to accretion, we define an equivalent $\alpha$ parameter for wind stress \citep[e.g.,][]{Tabone2022} by rearranging Equation~\eqref{eq:accretion_rate_raw} into a unified accretion rate formula:
\begin{equation}
    \dot{M}_{\mathrm{acc}} \approx \frac{2\pi}{\Omega_{\mathrm{K}}} \left( \overline{\alpha}_{\mathrm{Rey}} + \overline{\alpha}_{\mathrm{Max}} + \overline{\alpha}_{\mathrm{DW}} \right) c_{s,\mathrm{ave}}^2 \Sigma, \label{eq:accretion_rate}
\end{equation}
where the equivalent $\alpha$ parameter for the wind stress is:
\begin{equation}
    \alpha_{\mathrm{DW}} \coloneqq \frac{2R T_{z\varphi}}{c_{s,\mathrm{ave}}^2 \Sigma}.
\end{equation}
The viscous contribution $\dot M_{\mathrm{acc}}^{\mathrm{vis}}$ corresponds to the $\overline\alpha_{\mathrm{Rey}}+\overline\alpha_{\mathrm{Max}}$ term in Equation~\eqref{eq:accretion_rate}, and the wind contribution $\dot M_{\mathrm{acc}}^{\mathrm{DW}}$ to the $\overline\alpha_{\mathrm{DW}}$ term.

Winds are observed to be launched in our simulations. Thus, we also measure the mass-loss rate, defined as the net vertical mass flux across the upper and lower boundaries: $\dot{M}_{\mathrm{loss}} \coloneqq \overline{\left<\rho u_z\right>}\bigr|_{z=L_z^+} - \overline{\left<\rho u_z\right>}\bigr|_{z=L_z^-}$. We note that local simulations cannot accurately measure mass-loss rates \citep[e.g.,][]{BaiStone2013b}, so any reported mass-loss rate values are for reference only. To eliminate dimensional dependence, we further normalize $\dot{M}_{\mathrm{loss}}$ to the midplane average density $\rho_{\mathrm{mid}}$ and the midplane sound speed $c_{s,\mathrm{mid}}$. The dimensionless mass-loss rate is thus
\begin{equation}
    \dot{m}_{\mathrm{loss}} = \frac{\overline{\left<\rho u_z\right>}\bigr|_{z=L_z^+} - \overline{\left<\rho u_z\right>}\bigr|_{z=L_z^-}}{\rho_{\mathrm{mid}} c_{s,\mathrm{mid}}}.
\end{equation}

To characterize the relative significance of non-ideal MHD diffusivities, we employ dimensionless Elsasser numbers, defined as:
\begin{equation}
    \Lambda = \frac{v_{\mathrm{A}}^2}{\eta_O \Omega_{\mathrm{K}}},\quad
    {Ha} = \frac{v_{\mathrm{A}}^2}{\eta_H \Omega_{\mathrm{K}}},\quad
    {Am} = \frac{v_{\mathrm{A}}^2}{\eta_A \Omega_{\mathrm{K}}},
\end{equation}
where $v_{\mathrm{A}}\coloneqq\sqrt{{B^2}/{\rho}}$ is the Alfv\'{e}n speed in a plasma. Typically, self-sustained MRI turbulence requires these Elsasser numbers to exceed 1. Note that while we do not include the Hall effect in our simulations, we can still calculate the Hall Elsasser number for reference. We also monitor the quality factors of the MRI turbulence, defined as $Q_i = \lambda_{\mathrm{MRI},i}/\Delta i = 2\pi|v_{\mathrm{A},i}|/(\Omega_{\mathrm{K}}\Delta i)$ (with $i=y,z$ and $\Delta i$ the cell size in direction $i$), where $v_{\mathrm{A},i}=\sqrt{\langle B_i^2\rangle/\rho}$ is the $i$-component Alfv\'{e}n speed, i.e., the number of grid cells per most unstable MRI wavelength along each direction, together with the ratio of the Maxwell stress to the magnetic pressure, $\alpha_{\mathrm{mag}} \equiv -2\langle B_x B_y\rangle/\langle B^2\rangle$ \citep{Hawley2011}.

Finally, we also diagnose vertical energy transport, focusing on turbulent heating rate. Since turbulent heating arises from unresolved microscopic processes, we derive this rate via the total energy budget. The energy balance equation (horizontally and time-averaged) can be written as (see Appendix~\ref{app:energy} for the detailed derivation):
\begin{equation}
\begin{aligned}
    \overline{\left<\nabla \cdot (E_g \boldsymbol{u})\right>} + \overline{\left<P \nabla \cdot \boldsymbol{u}\right>} &= \overline{q_{\mathrm{turb}}} + \overline{q_{\mathrm{irr}}} + \overline{q_{\mathrm{Joule}}} \\
    &\quad +\overline{\left<c G^0\right>}-\overline{\langle\boldsymbol{u} \cdot \boldsymbol{G}\rangle}. \label{eq:energy_balance_full}
\end{aligned}
\end{equation}
The term $\overline{\left<c G^0\right>} - \overline{\langle\boldsymbol{u} \cdot \boldsymbol{G}\rangle}$ represents the net radiative heating of the gas internal energy: $cG^0$ is the volume-integrated radiative exchange rate, while $-\boldsymbol{u}\cdot\boldsymbol{G}$ subtracts the work done by radiation forces on the gas kinetic energy (which enters the kinetic energy budget instead). In our simulations, $\overline{\langle\boldsymbol{u} \cdot \boldsymbol{G}\rangle}$ is typically negligible (as radiation pressure is orders of magnitude smaller than gas pressure).
For the $c G^0$ term, we have from the equation of radiation transport in the vertical direction
$\partial_t (cE_r/\hat{c}) + \nabla \cdot \boldsymbol{F}_r = -c G^0$. In
steady state, we expect $\overline{\left<c G^0\right>} = -\overline{\left<\partial_z F_{r,z}\right>}$, where $F_{r,z}$ is the vertical component of the radiation flux. Substituting this into Equation~\eqref{eq:energy_balance_full} yields:
\begin{equation}
    \partial_z \overline{\left<E_g u_z\right>} + \overline{\left<P \nabla \cdot \boldsymbol{u}\right>} + \partial_z \overline{\left<F_{r,z}\right>} = \overline{q_{\mathrm{turb}}} + \overline{q_{\mathrm{irr}}} + \overline{q_{\mathrm{Joule}}}. \label{eq:energy_balance_simplified}
\end{equation}
We define the left-hand side of Equation~\eqref{eq:energy_balance_simplified} as the total cooling rate, and the right-hand side as the total heating rate $\overline{q_{\mathrm{tot}}} = \overline{q_{\mathrm{turb}}} + \overline{q_{\mathrm{irr}}} + \overline{q_{\mathrm{Joule}}}$. The turbulent heating rate $\overline{q_{\mathrm{turb}}}$ is then derived by subtracting the irradiation and Joule heating rates from the total heating rate.

\subsection{Simulation Parameters and Units Conversion}
\label{sec:method:setup:rsla}
The inclusion of non-ideal MHD effects imposes strict constraints on the timestep; thus, we employ the super-time-stepping (STS) method to accelerate the computation. Across all simulations, we adopt the same asymptotic-preserving time integrator as implemented in \citet{He2024} and the piecewise-linear reconstruction scheme \citep{2020ApJS..249....4S}.
When STS is activated, the physical speed of light introduces a significant computational challenge due to its orders-of-magnitude difference from other signal velocities (e.g., sound speed, Alfv\'{e}n speed). To mitigate this issue, we employ the reduced speed of light approximation (RSLA), which uses an artificial speed of light $\hat{c}$. Specifically, $\hat{c}$ is smaller than the physical speed of light $c$ but significantly larger than other signal velocities in the system. This approximation enables a substantial increase in the timestep, thereby improving computational efficiency. In the present work, we adopt a fiducial $\hat{c}/c$ ratio of $3\times10^{-3}$.

We consider two sets of magnetic field strengths, characterized by the plasma beta parameter $\beta_m$ (defined in Section~\ref{sec:method:setup:ic}). Since the initial $\beta_m$ is defined relative to the initial gas pressure, scaling of $\beta_m$ is required for cold-start simulations to maintain the same magnetic field strengths as hot-start runs: for hot-start runs, we use $\beta_m = 10^4$ and $10^5$; for cold-start runs, the corresponding scaled values are $\beta_m = 4{,}472.1$ and $44{,}721$, respectively. Additionally, we explore a range of surface densities to assess their effects on the simulation results.

For the code units, we set the initial density $\rho_0 = 1$, initial isothermal sound speed $c_{s,0} = 1$, and Keplerian angular velocity $\Omega_{\mathrm{K}} = 1$. Consequently, the initial vertical scale height $H_0 = c_{s,0}/\Omega_{\mathrm{K}} = 1$, initial temperature $T_0 = 1$, and the pressure (and energy density) unit $P_0 = \rho_0 c_{s,0}^2 = 1$. Since the quantity $aT^4/\rho c_s^2$ is dimensionless, the code value of the radiation constant satisfies ${a_{\mathrm{phy}} T_{0,\mathrm{phy}}^4}/{\rho_{\mathrm{phy}} c_{s,\mathrm{phy}}^2} ={a T_0^4}/{\rho_0 c_{s,0}^2} = a$,
where $a$ denotes the code value of the radiation constant, and the subscript ``phy'' indicates physical quantities.

For a solar-mass central star ($M_*=1\,M_\odot$), the physical units of velocity and angular velocity are given by $c_{s,\mathrm{phy}} = 1.88\sqrt{{T_0}/ {1000\,\mathrm{K}}} \,\mathrm{km\,s^{-1}}$ and $\Omega_{\mathrm{K,phy}} = 2\pi/(365.2422 \times 86400) \cdot R_{\mathrm{AU}}^{-3/2} \,\mathrm{s^{-1}}$, where $R_{\mathrm{AU}}=R/1\,\mathrm{AU}$. The density unit $\rho_{0,\mathrm{phy}}$ is related to the initial physical surface density $\Sigma_{0,\mathrm{phy}}$ by $\Sigma_{0,\mathrm{phy}} = \sqrt{2\pi} \rho_{0,\mathrm{phy}} H_{\mathrm{phy}}$, where $H_{\mathrm{phy}}$ is the physical scale height. We convert simulation results to physical units using the above-defined relations.

In summary, we examine the impacts of the following physical parameters on disk dynamics:
\begin{itemize}
    \item Radius: $R = 0.1\,\mathrm{AU}, 0.3\,\mathrm{AU}, 1.0\,\mathrm{AU}$
    \item Initial temperature: $T_0 = 1500\,\mathrm{K}$ (hot start); $T_0 = 300\,\mathrm{K}$ (cold start)
    \item Initial magnetic field strength (characterized by $\beta_m$): $\beta_m = 10^5, 10^4$ (hot start); $\beta_m = 44{,}721, 4{,}472.1$ (cold start)
    \item Surface density: $\Sigma_0 = 300\,\mathrm{g\,cm^{-2}}$, $1000\,\mathrm{g\,cm^{-2}}$, $3000\,\mathrm{g\,cm^{-2}}$, $10{,}000\,\mathrm{g\,cm^{-2}}$
\end{itemize}
Detailed parameters for each simulation run are listed in Table~\ref{tab:paras:hot} (hot branch); the failed hot-start and cold-start runs are summarized in Appendix~\ref{app:full}. Run names follow the pattern distance (AU) -- $\Sigma_0/10^3\,\mathrm{g\,cm^{-2}}$ -- $\beta_m$ index (4 for $10^4$, 5 for $10^5$) -- resolution (HR for high resolution, LR for low resolution). All HR runs have a resolution of $30/H_0\times15/H_0\times 30/H_0$ in a domain of $4H_0\times8H_0\times 12H_0$ unless otherwise noted, while LR runs have $16/H_0\times 8/H_0 \times 16/H_0$ with the same domain size.
\begin{table*}[htb!]
    \centering
    \begin{tabular}{cccccccc}
    \hline
      & $T_{\mathrm{mid}}$ & $\overline{\alpha}_{\mathrm{Rey}}$ & $\overline{\alpha}_{\mathrm{Max}}$ & $\overline{\alpha}_{\mathrm{DW}}$ & $\sqrt{\left<\delta v^2\right>}/c_{s,\mathrm{mid}}$ & $\dot{M}_{\mathrm{acc}}^{\mathrm{vis}}$ & $\dot{M}_{\mathrm{acc}}^{\mathrm{DW}}$  \\
     Run & $(\mathrm{K})$ & $(\times 10^{-3})$ & $(\times 10^{-3})$ & $(\times 10^{-3})$ &  & $(M_\odot\,\mathrm{yr}^{-1})$ & $(M_\odot\,\mathrm{yr}^{-1})$  \\
    \hline
    R0.3-S10-b5-HR &  $1484$ & $6.4$ & $25$ & $0.42$ & $0.27$ & $1.4 \times 10^{-6}$ & $3.6 \times 10^{-8}$  \\
    \hline
    R0.3-S3-b5-HR &  $1367$ & $8.6$ & $33$ & $0.67$ & $0.30$ & $4.9 \times 10^{-7}$ & $1.6 \times 10^{-8}$  \\
    \hline
    R0.3-S10-b4-HR &  $1460$ & $21$ & $90$ & $6.5$ & $0.46$ & $3.1 \times 10^{-6}$ & $3.7 \times 10^{-7}$  \\
    \hline
    R0.3-S3-b4-HR &  $1364$ & $19$ & $78$ & $4.0$ & $0.43$ & $1.0 \times 10^{-6}$ & $8.3 \times 10^{-8}$  \\
    \hline
    R0.3-S1-b4-HR &  $1289$ & $10$ & $37$ & $7.2$ & $0.39$ & $1.7 \times 10^{-7}$ & $5.4 \times 10^{-8}$  \\
    \hline
    R0.3-S10-b5-LR &  $1479$ & $6.0$ & $24$ & $0.40$ & $0.26$ & $1.3 \times 10^{-6}$ & $3.5 \times 10^{-8}$  \\
    \hline
    R0.3-S3-b5-LR &  $1356$ & $5.3$ & $21$ & $0.76$ & $0.23$ & $3.1 \times 10^{-7}$ & $1.8 \times 10^{-8}$  \\
    \hline
    R0.3-S10-b4-LR &  $1456$ & $21$ & $86$ & $6.6$ & $0.48$ & $3.0 \times 10^{-6}$ & $3.7 \times 10^{-7}$  \\
    \hline
    R0.3-S3-b4-LR &  $1361$ & $14$ & $57$ & $4.0$ & $0.37$ & $7.5 \times 10^{-7}$ & $8.4 \times 10^{-8}$  \\
    \hline
    R0.3-S1-b4-LR &  $1271$ & $8.9$ & $34$ & $8.0$ & $0.38$ & $1.5 \times 10^{-7}$ & $5.6 \times 10^{-8}$  \\
    \hline
    R0.1-S10-b5-LR &  $1983$ & $6.9$ & $28$ & $1.0$ & $0.28$ & $3.8 \times 10^{-7}$ & $2.2 \times 10^{-8}$  \\
    \hline
    R0.1-S3-b5-LR &  $1477$ & $5.2$ & $22$ & $1.7$ & $0.22$ & $6.5 \times 10^{-8}$ & $8.3 \times 10^{-9}$  \\
    \hline
    R0.1-S10-b4-LR &  $2045$ & $16$ & $66$ & $13$ & $0.43$ & $6.1 \times 10^{-7}$ & $2.0 \times 10^{-7}$  \\
    \hline
    R0.1-S3-b4-LR &  $1460$ & $15$ & $63$ & $15$ & $0.39$ & $1.3 \times 10^{-7}$ & $4.8 \times 10^{-8}$  \\
    \hline
    R0.1-S1-b4-LR &  $1383$ & $11$ & $44$ & $12$ & $0.32$ & $3.8 \times 10^{-8}$ & $1.7 \times 10^{-8}$  \\
    \hline
    R1.0-S10-b5-LR &  $1346$ & $6.6$ & $26$ & $0.19$ & $0.25$ & $7.7 \times 10^{-6}$ & $8.9 \times 10^{-8}$  \\
    \hline
    R1.0-S10-b4-LR &  $1345$ & $15$ & $63$ & $1.5$ & $0.36$ & $1.6 \times 10^{-5}$ & $6.1 \times 10^{-7}$  \\
    \hline
    R1.0-S3-b4-LR &  $1301$ & $11$ & $41$ & $3.0$ & $0.37$ & $3.4 \times 10^{-6}$ & $3.9 \times 10^{-7}$  \\
    \hline
    \end{tabular}
    \caption{Summary of hot branch runs. Runs are named by distance (AU) -- $\Sigma_0/10^3\,\mathrm{g\,cm^{-2}}$ -- $\beta_m$ index -- resolution (HR/LR); see Section~\ref{sec:method:setup:rsla} for details. All runs have domain size $4H_0 \times 8H_0 \times 12H_0$, initial temperature $T_0=1500\,\mathrm{K}$, and resolution $30/H_0 \times 15/H_0 \times 30/H_0$ (HR) or $16/H_0 \times 8/H_0 \times 16/H_0$ (LR). The midplane temperature $T_{\mathrm{mid}}$ is averaged over $\pm 2H_0$; $\sqrt{\langle\delta v^2\rangle}$ over $\pm H_0$ normalized by $c_{s,\mathrm{mid}}$, with $\delta v\equiv|\boldsymbol{v}-\left<\boldsymbol{v}\right>|$ the magnitude of the velocity fluctuation; and the three $\alpha$ parameters are measured between the FUV ionization fronts. $\dot{M}_{\mathrm{acc}}^{\mathrm{vis}}$ and $\dot{M}_{\mathrm{acc}}^{\mathrm{DW}}$ denote the viscous and wind-driven contributions to the accretion rate.}
    \label{tab:paras:hot}
\end{table*}

We choose 0.3~AU as the fiducial radius, with a fiducial $\beta_m=10^5$.

\section{Fiducial Simulations and Results}\label{sec:fiducial}
In this section, we present a series of fiducial simulations under both cold and hot initial conditions. We anticipate two distinct evolutionary branches: a cold branch exhibiting laminar behavior in agreement with previous studies \citep{BaiStone2013b}, and a hot branch capable of sustaining the MRI turbulence. Although our primary objective is to identify the physical conditions that enable the hot state in protoplanetary disks, we first establish a baseline by analyzing the simpler cold branch.

\begin{figure*}[htbp!]
  \centering
    \includegraphics[width=\linewidth]{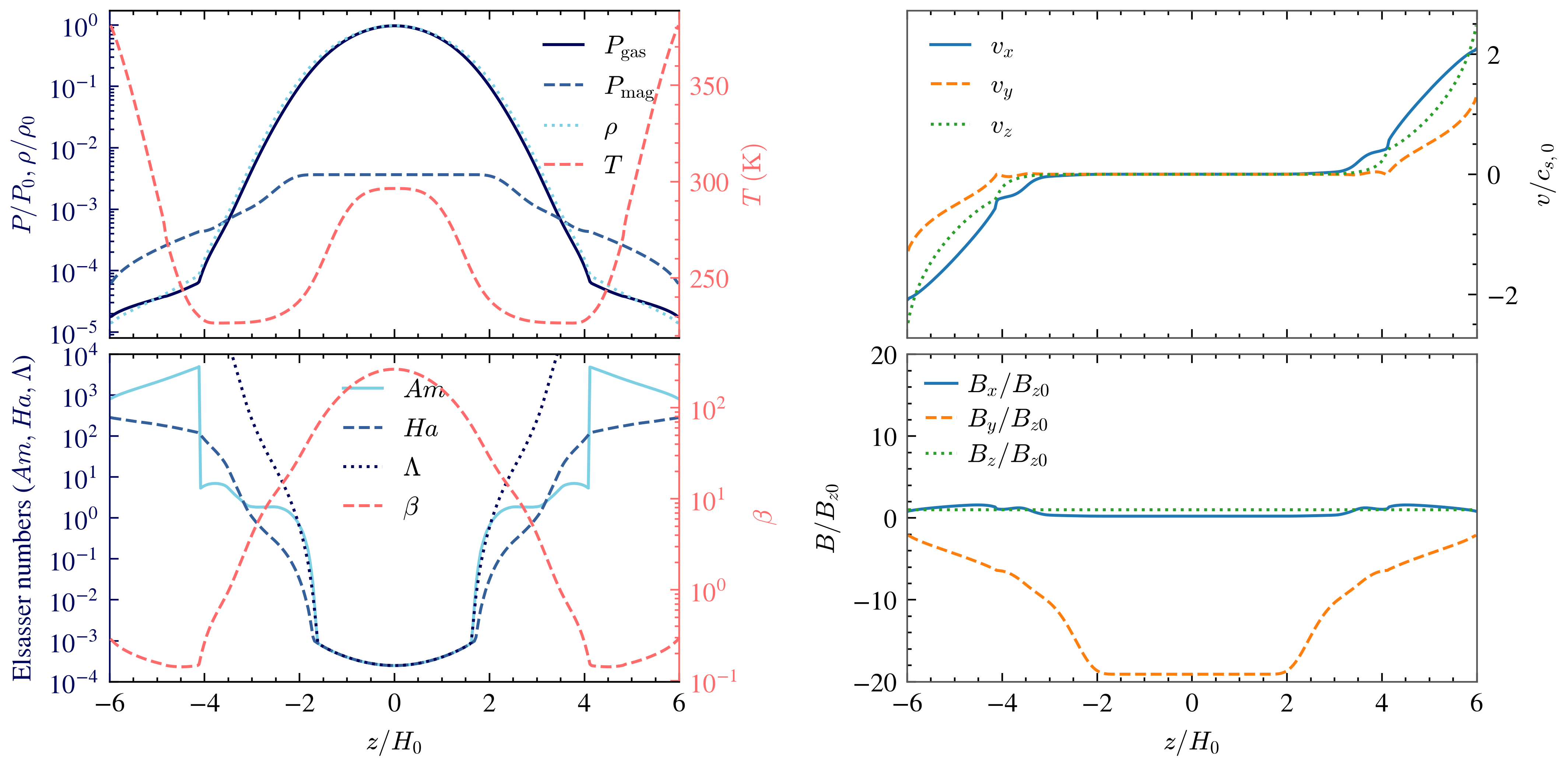}
  \caption{Vertical structure of the cold start (Run R0.3-S1-b5-C). Top left: gas pressure (dark-blue solid), magnetic pressure (blue dashed), density (cyan dotted), and temperature (red dashed). Top right: radial, azimuthal, and vertical velocity components (blue solid, orange dashed, and green dotted, respectively). Bottom left: $Am$ (light-blue solid), $Ha$ (dark-blue dashed), $\Lambda$ (navy dotted), and plasma $\beta$ (red dash-dotted). Bottom right: $B_x$, $B_y$, and $B_z$ (blue solid, orange dashed, and green dotted, respectively), normalized by $B_{z0}$. Axes give the units and normalizations.}
    \label{fig:panel4_3m5c}
\end{figure*}

\subsection{Cold Branch}
We first analyze the cold branch, the underlying physics of which is relatively straightforward and well-studied. This branch can be reached via two distinct pathways: (1) a ``cold start'', initiated from a thermally cold state, and (2) a ``failed hot start'', wherein the disk begins hot but fails to sustain that state. Despite following different evolutionary trajectories, both scenarios converge to a similar quasi-steady final state. For these fiducial runs, we adopt a surface density of $\Sigma_0 = 1000\,\mathrm{g\,cm^{-2}}$.

The cold branch is characterized by MRI suppression and a laminar state. Because this laminar state is inherently uniform in the horizontal plane, we can reduce the horizontal domain size to just $6\times6$ cells without altering the resolution per scale height, as validated in previous studies (e.g., \citealt{BaiStone2013b}). We refer to these reduced-domain runs as quasi-1D simulations, and we employ them for all subsequent cold-start analyses.

\subsubsection{Cold Start}\label{sec:cold:start}

We first examine Run R0.3-S1-b5-C, initialized with a temperature of $T_0 = 300\,\mathrm{K}$. At such a low temperature, the initial ionization level is insufficient to support the development of the MRI,
and the disk quickly relaxes and sustains a laminar state.
We extract the final state profiles (averaged over the time interval $t/(2\pi) \in [99, 100]$), as presented in Figure~\ref{fig:panel4_3m5c}. The results are generally consistent with previous studies using an isothermal equation of state (e.g., \citealt{BaiStone2013b}), showing the suppression of the MRI and launching of MHD disk winds. With radiation transport, our results further self-consistently reproduce a vertical temperature profile similar to \citet{ShojiMori2019} and \citet{BethuneLatter2020}. Below, we briefly summarize the general properties of the steady-state solution.

The disk vertical profile is best explained by the Elsasser number profiles. At the midplane, $\Lambda$ and $Am$ drop below $10^{-3}$, making the magnetic field almost fully decoupled from the gas. The $Am$ value rises to unity beyond about $\pm 2H_0$ (where X-ray ionization penetrates), followed by an abrupt increase of $Am$ due to FUV ionization. Given the Elsasser number profiles, magnetic fields are radially sheared to produce a much stronger toroidal field in the better-coupled disk upper layers. The generation of toroidal field is dissipated by non-ideal MHD effects in the bulk disk, leading to an equilibrium magnetic field profile, where the field strength plateaus within $z=\pm 2H_0$. This can be understood by noting that magnetic fields must be straight (i.e., current-free) in the decoupled region with $\Lambda, Am\ll 1$. In the disk upper layers, the disk becomes magnetically dominated (plasma $\beta<1$), and a strong gradient of toroidal field launches the disk outflow, as seen from the pressure and velocity profiles. Beyond the FUV front, the flow gets significantly accelerated toward supersonic and Alfv\'{e}nic speeds, and toroidal field generation is simply advected away by the outflow.

The velocity and magnetic field profiles reveal that the steady state exhibits odd-$z$ symmetry, where the field lines on the two disk surfaces bend in opposite directions. In a real global disk, the physical wind solution is expected to follow an even-$z$ symmetry, requiring the horizontal field to change sign across the disk. This discrepancy is a well-known issue in shearing-box simulations \citep{BaiStone2013b}, where the neglect of global curvature leaves no distinction between the inner and outer radial boundaries, and whether the system ends up in an odd-$z$ or even-$z$ symmetry solution is a random selection. On the other hand, the wind solution on each side of the disk closely follows the physical solution, and we thus will not concern ourselves with the symmetry issue further.

Thermodynamically, the disk vertical temperature profile follows the standard passive disk, featuring three distinct vertical regions: a warm disk atmosphere ($\sim 380\,\mathrm{K}$) heated by irradiation, a transition zone with a steep temperature gradient at the irradiation surface where the effective irradiation optical depth $\tau_{\mathrm{irr}}/\mu_{\mathrm{irr}}\approx1$, and a cold, near-isothermal bulk disk ($\sim 230\,\mathrm{K}$). Our simulations reproduce this qualitative behavior. One noticeable deviation is that a temperature bump persists at the midplane. This is an artifact of limited simulation runtime: in the optically thick midplane, cooling is mediated by radiative diffusion with a characteristic timescale that we estimate to be $\sim 100$ orbits, which is comparable to our total simulation time, and hence the disk still partially preserves its initial temperature ($\sim 300\,\mathrm{K}$). More quantitatively, we have tested in our method paper \citep{Wang} that we can reproduce the analytic vertical temperature profile solution of \citet{ShojiMori2019} under hydrostatic equilibrium. With wind launching, there are minor deviations as the analytic solution no longer exactly holds, but overall, the fact that the temperature profile resembles a passive disk reinforces that Joule heating is generally negligible in our simulations, consistent with previous studies \citep{ShojiMori2019,BethuneLatter2020}.

As detailed in Section~\ref{sec:diagn}, although the Reynolds stress is negligible in this laminar state, the Maxwell stress produced by the ordered magnetic field can still drive radial and vertical angular momentum transport. Quantitatively, we find $\alpha_{\mathrm{Rey}}< 10^{-6}$, whereas $\alpha_{\mathrm{Max}}\approx 3.5\times 10^{-4}$ and $\alpha_{\mathrm{DW}}\approx 5.7\times10^{-3}$. Thus, despite the complete suppression of the MRI, the disk dynamics are still governed by magnetic fields (dominated by the magnetized disk wind). Using Equation~\eqref{eq:accretion_rate}, the corresponding total accretion rate is calculated to be $9.7\times10^{-9}\,M_\odot\,\mathrm{yr}^{-1}$ (with a wind-driven contribution of $9.4\times10^{-9}\,M_\odot\,\mathrm{yr}^{-1}$), which is comparable to the values reported in \citet{BaiStone2013b}.

\begin{figure*}[htbp!]
  \centering
  \includegraphics[width=\linewidth]{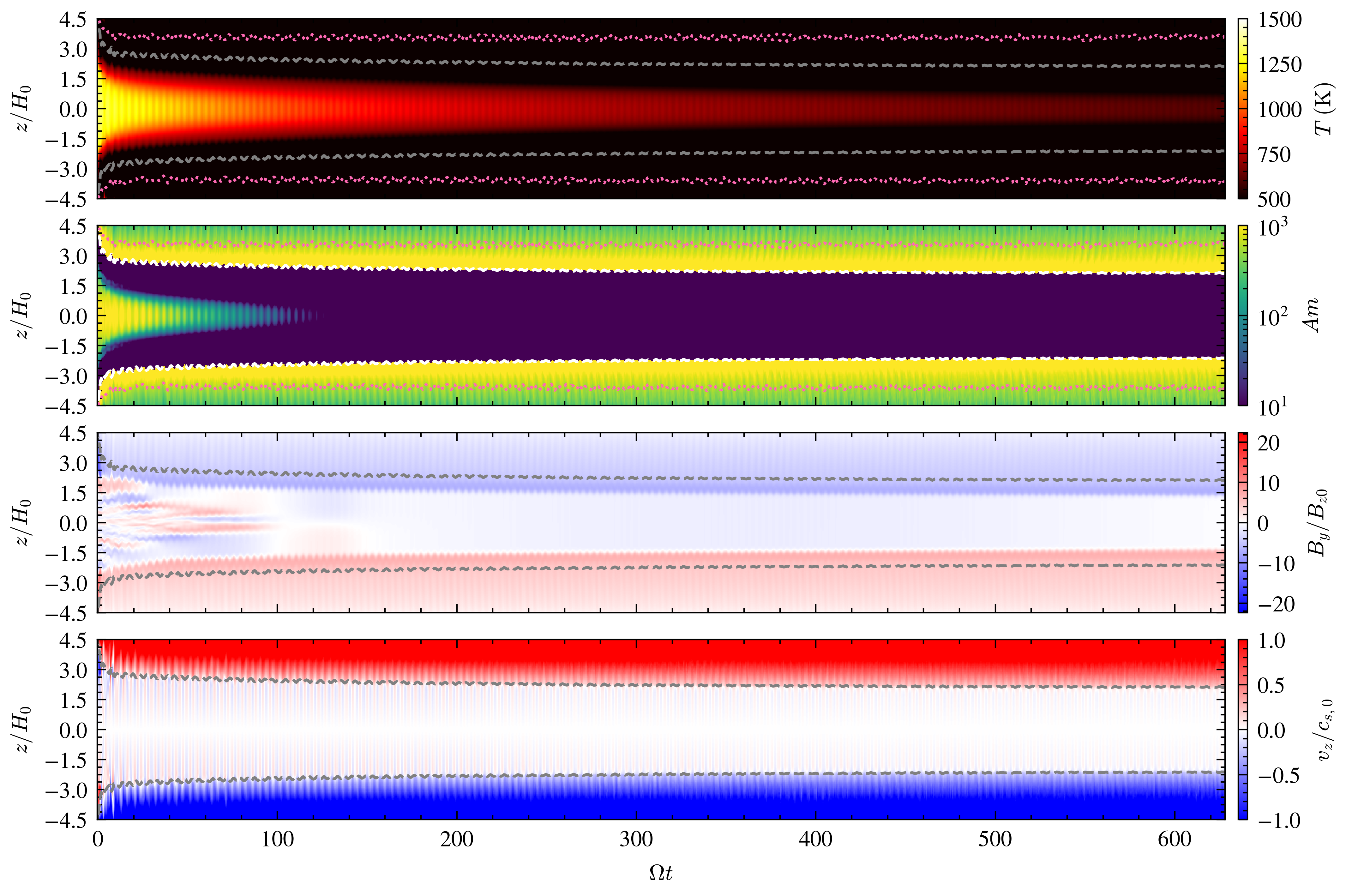}
  \caption{Spacetime diagram of the failed hot start (Run R0.3-S1-b5-HR). From top to bottom: $T$, $Am$, $B_y$ (normalized by $B_{z0}$), and $v_z$ (in units of $c_{s,0}$). Dashed lines: FUV ionization fronts (gray; white in the $Am$ panel); dotted lines: $\tau_{\mathrm{irr}}/\mu_{\mathrm{irr}}=1$ (pink, only in the $T$ and $Am$ panels). Time is measured from $t_{\mathrm{rts}}$ (Section~\ref{sec:method:setup}).}
  \label{fig:htc}
\end{figure*}

\subsubsection{Failed Hot Start}\label{sec:failed:start}
We now examine Run R0.3-S1-b5-HR\footnote{To avoid density floor effects as the disk cools and contracts, this simulation employs a reduced vertical domain of $9H_0$ instead of $12H_0$. The final midplane scale height is expected to drop to $\sim 40\% H_0$.}, which is initialized with a high temperature of $T_0 = 1500\,\mathrm{K}$. The spacetime diagram of this run is shown in Figure~\ref{fig:htc}.

Despite starting with a relatively high ambipolar Elsasser number ($Am \sim 10^3$) under fully developed MRI turbulence, the disk undergoes rapid radiative cooling and transitions to a cold, laminar state. This is because at a surface density of $\Sigma_0=1000\,\mathrm{g\,cm^{-2}}$, the disk lacks sufficient optical depth to retain the heat generated by the turbulence. As the simulation proceeds, thermal energy is rapidly radiated away, causing the midplane temperature to drop below $1000\,\mathrm{K}$ within $\sim 30$ orbits. This temperature drop drastically reduces the ionization fraction, driving $Am$ down to $\sim 10^{-2}$. Consequently, non-ideal MHD effects dominate, effectively suppressing the MRI and leaving a laminar magnetic field configuration. The system ultimately converges toward the same laminar steady state observed in the cold starts, including a midplane temperature bump that would take longer to flatten than our simulation time.

That this run fails at $\Sigma_0=1000\,\mathrm{g\,cm^{-2}}$ can be understood from a one-zone thermal balance, which also yields the threshold surface density for the hot branch. Approximating the turbulent dissipation rate by viscous dissipation with the measured stress parameter $\alpha$, the heating rate per unit surface area is $\mathcal Q_+\simeq(3/2)\,\alpha\Sigma c_s^2\Omega$ \citep[e.g.,][]{Bai2026}, balanced in the hot state by radiative cooling through the two disk surfaces in the optically thick, diffusive limit, $\mathcal Q_-\simeq(16/3)\,\sigma_{\mathrm{SB}}T^4/(\kappa_{\mathrm{R}}\Sigma)$, where $\sigma_{\mathrm{SB}}$ is the Stefan--Boltzmann constant. Note that $\kappa_{\mathrm{R}}$ must be evaluated at the hot-branch midplane temperature, where much of the dust has sublimated: in our opacity table, $\kappa_{\mathrm{R}}$ drops to $\sim 0.07$--$0.7\,\mathrm{cm^2\,g^{-1}}$ at the relevant midplane densities. Requiring the balance at the hot-branch midplane temperature $T_{\mathrm{mid}}$ gives
\begin{equation}
\Sigma_{\mathrm{th}}\simeq\left[\frac{32}{9}\,
\frac{\sigma_{\mathrm{SB}}T_{\mathrm{mid}}^4}
{\alpha\,\kappa_{\mathrm{R}}(T_{\mathrm{mid}},\rho_{\mathrm{mid}})\,
c_s^2\,\Omega}\right]^{1/2},
\label{eq:sigma_th}
\end{equation}
with $\rho_{\mathrm{mid}}=\Sigma_{\mathrm{th}}/(\sqrt{2\pi}\,c_s/\Omega)$ solved for self-consistently. Inserting the measured $\alpha$ and $T_{\mathrm{mid}}$ of the first hot-branch runs to the right of the turning point (Table~\ref{tab:paras:hot}) yields $\Sigma_{\mathrm{th}}\approx 5.5\times10^2$ and $1.6\times10^3\,\mathrm{g\,cm^{-2}}$ at $0.3$~AU for $\beta_m=10^4$ and $10^5$, $\approx 4.5\times10^2$ and $1.1\times10^3\,\mathrm{g\,cm^{-2}}$ at $0.1$~AU, and $\approx 1.9\times10^3$ and $5.6\times10^3\,\mathrm{g\,cm^{-2}}$ at $1.0$~AU, all within the measured ranges of the turning points (Table~\ref{tab:turning}). Given the one-zone approximations, this level of agreement suggests that the threshold surface density is largely set by the balance between turbulent heating and radiative cooling at the reduced, partially sublimated opacity.

\begin{table}[htb!]
    \centering
    \begin{tabular}{ccccc}
    \hline
     $R$ & $\beta_m$ & $\Sigma_{\mathrm{th}}$ & $\dot{M}_{\mathrm{acc}}^{\mathrm{vis}}$ & $\dot{M}_{\mathrm{acc}}^{\mathrm{DW}}$ \\
     & & ($10^3\,\mathrm{g\,cm^{-2}}$) & ($M_\odot\,\mathrm{yr}^{-1}$) & ($M_\odot\,\mathrm{yr}^{-1}$) \\
     \hline
     0.3 & $10^{4}$ & 0.3--1 & $1.7 \times 10^{-7}$ & $5.4 \times 10^{-8}$\\
     \hline
     0.3 & $10^{5}$ & 1--3 & $4.9 \times 10^{-7}$ & $1.6 \times 10^{-8}$\\
     \hline
     0.1 & $10^{4}$ & 0.3--1 & $3.8 \times 10^{-8}$ & $1.7 \times 10^{-8}$\\
     \hline
     0.1 & $10^{5}$ & 1--3 & $6.5 \times 10^{-8}$ & $8.3 \times 10^{-9}$\\
     \hline
     1.0 & $10^{4}$ & 1--3 & $3.4 \times 10^{-6}$ & $3.9 \times 10^{-7}$\\
     \hline
     1.0 & $10^{5}$ & 3--10 & $7.7 \times 10^{-6}$ & $8.9 \times 10^{-8}$\\
    \hline
    \end{tabular}
    \caption{Position and accretion rate of turning point. The accretion rate is the value of the first run to the right of the turning point.}
    \label{tab:turning}
\end{table}

We point out two more features from this simulation run. First, the system relaxes to the desired even-$z$ symmetry state, which is again a consequence of random selection. Second, the system still undergoes some small-amplitude vertical oscillations in the final state, which are inherited from the initial state. Nevertheless, they do not affect the overall solution.

For all simulations within the cold branch (including this failed hot start), we quantify the angular momentum transport by calculating the Reynolds, Maxwell, and wind stresses, as listed in the tables of Appendix~\ref{app:full}. The data indicate that the accretion rate and wind stress both scale systematically with the magnetic field strength. Therefore, we confirm the finding of \citet{BaiStone2013b} that magnetized winds dominate accretion in the MRI-inactive cold branch.

\subsection{Hot Branch}

In contrast to the cold branch, the hot branch is characterized by a more complex feedback loop among ionization chemistry, non-ideal MHD effects, activation of turbulence, and radiation transport.
We analyze the fiducial hot branch run R0.3-S3-b5-HR at 0.3~AU, initialized with a surface density of $\Sigma_0 = 3000\,\mathrm{g\,cm^{-2}}$, an initial temperature of $T_0 = 1500\,\mathrm{K}$, and an initial plasma beta $\beta_m=10^5$.

\subsubsection{General Evolution}

\begin{figure*}[htbp!]
\centering
\includegraphics[width=\linewidth]{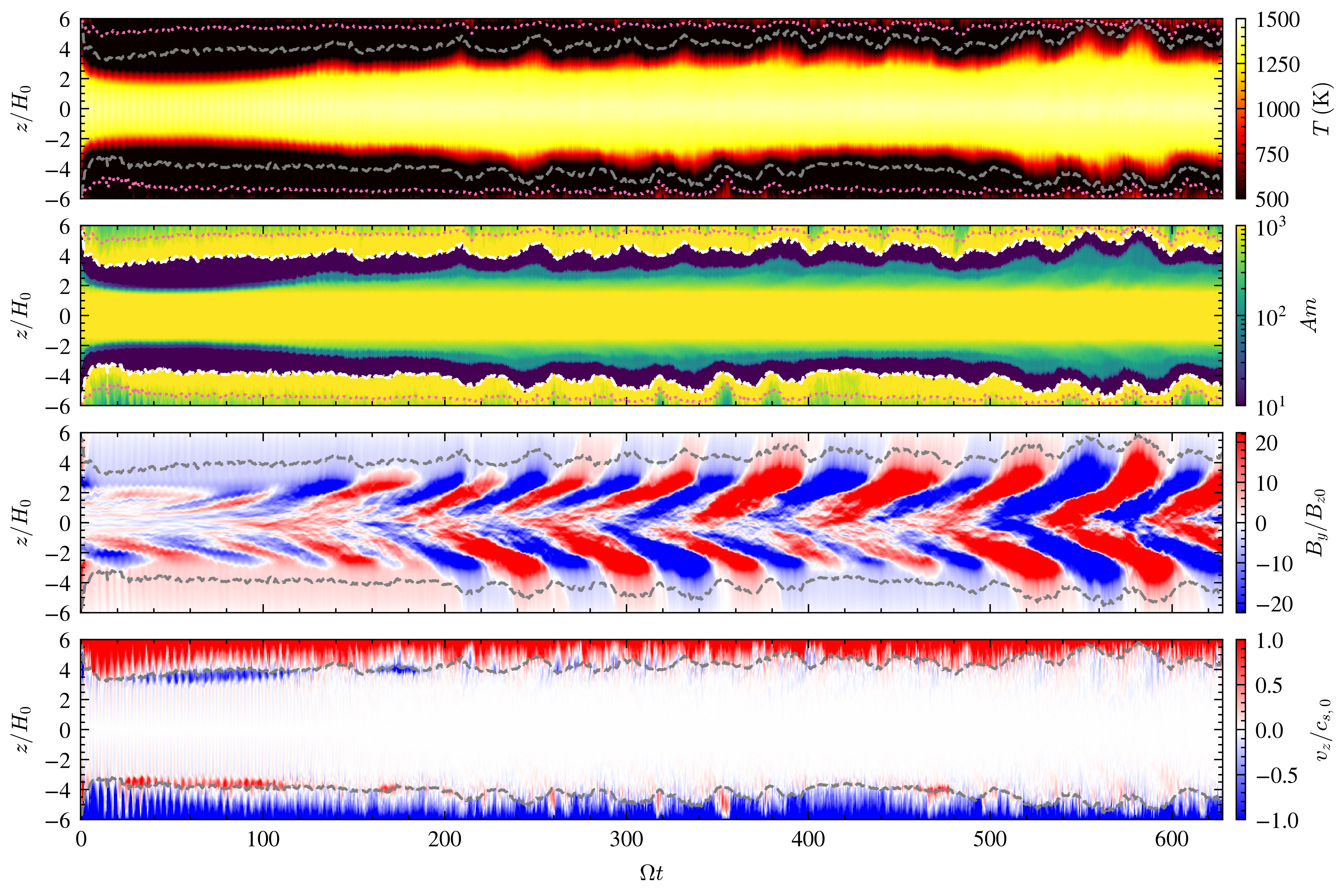}
\caption{Same as Figure~\ref{fig:htc}, but for the sustained hot start (Run R0.3-S3-b5-HR).}
\label{fig:hth}
\end{figure*}

The general progression of this fiducial run is best seen in the spacetime diagram presented in Figure~\ref{fig:hth}. After radiation is turned on, the disk undergoes initial cooling during the first $\sim 3$--$4$ orbits, similar to the failed hot-start case.
However, the trend is reversed over the subsequent evolution, and after about 20 orbits of transient phase (as seen in the $B_y$ panel), the disk achieves a new saturated MRI turbulent state.
In the saturated state, the midplane $Am$ exceeds $10^3$; the same holds for the Ohmic Elsasser number $\Lambda$, indicating near-ideal MHD conditions. Correspondingly,
the azimuthal magnetic field $B_y$ in the spacetime diagram undergoes periodic reversals exhibiting the typical ``butterfly pattern'' characteristic of the MRI dynamo. Throughout the evolution, the midplane temperature remains above $1200\,\mathrm{K}$, ensuring sufficient thermal ionization consistent with the elevated Elsasser numbers.
Moreover, the outflow velocity at the vertical boundaries indicates the presence of a disk wind. Unlike the failed hot-start case, the wind in this simulation is turbulent and intermittent.

Overall, this evolutionary behavior highlights that a positive feedback loop is operating. With sufficient surface density/optical depth, the disk can stay warm enough to sustain thermal ionization, allowing for the MRI to be sustained, which keeps generating turbulent heating and counteracts radiative cooling.

\subsubsection{The Saturated State}

\begin{figure*}[htbp!]
  \centering
    \includegraphics[width=\linewidth]{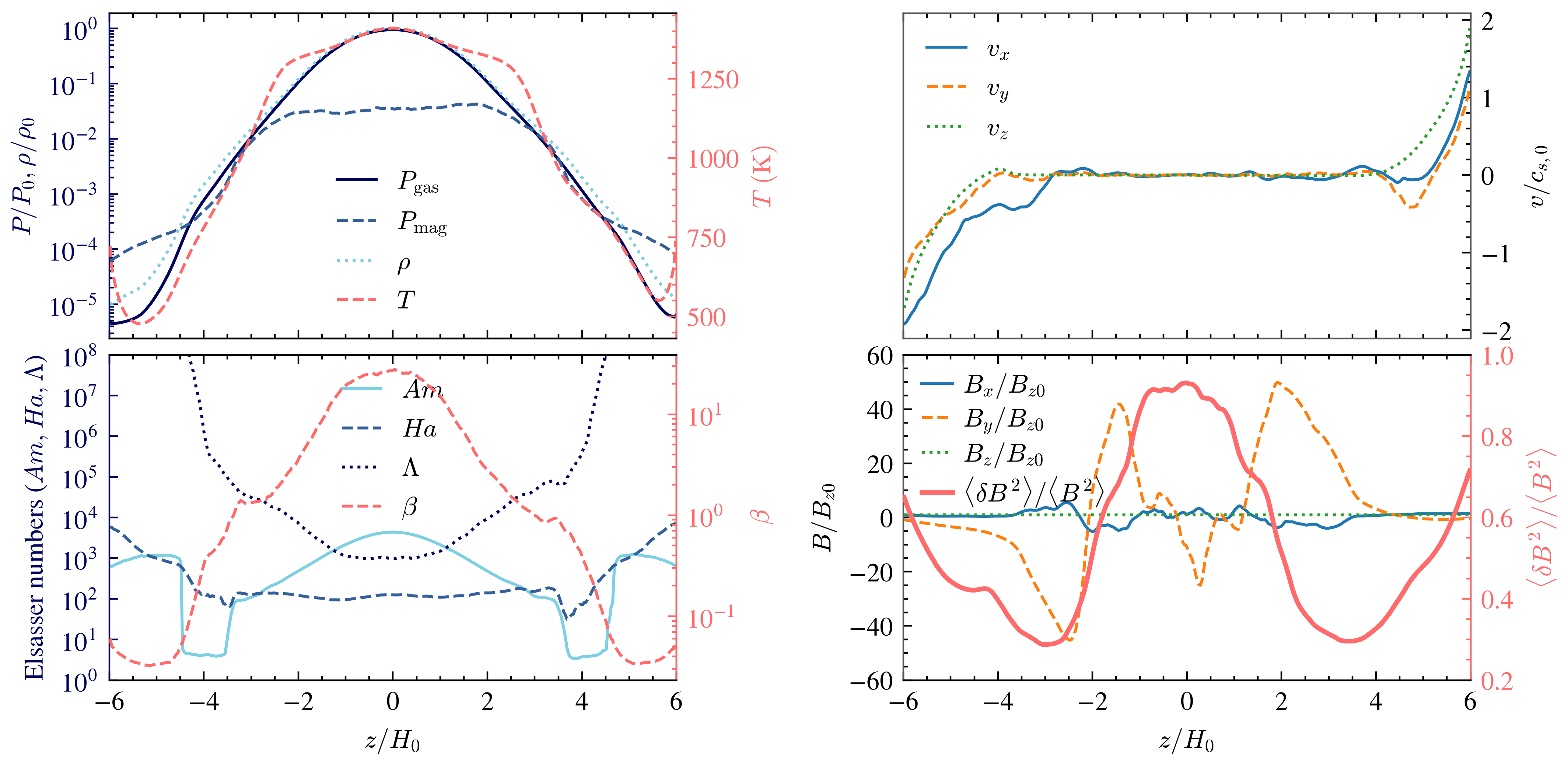}
  \caption{Vertical profiles of the hot branch saturated state (Run R0.3-S3-b5-HR), averaged over the $xy$-plane and the last three dynamo cycles. Panel layout and colors are the same as in Figure~\ref{fig:panel4_3m5c}; the red solid curve in the bottom-right panel is $\langle\delta B^2\rangle/\langle B^2\rangle$. $P_{\mathrm{mag}}$, $Am$, $Ha$, $\Lambda$, and $\beta$ are medians; $v_z$ and $\langle\delta B^2\rangle/\langle B^2\rangle$ are time averages; $v_x$, $v_y$, $B_x$, $B_y$, and $B_z$ are final-orbit averages (their signed long-window means cancel by dynamo sign reversals).}
  \label{fig:p4h3f5}
\end{figure*}

We now examine the vertical structure of the hot branch saturated state; Figure~\ref{fig:p4h3f5} shows the $xy$- and time-averaged profiles of most fluid quantities of interest. One major difference from the cold branch is the much hotter midplane with $T\gtrsim 1200\,\mathrm{K}$, appearing as a bump in the temperature profile
extending to $z=\pm 3H_0$. The temperature falls off toward the upper layers as vertical optical depth drops, as expected for optically thick radiative diffusion, down to $\lesssim 500$ K. In the meantime, with significant magnetic levitation in the disk surface, the irradiation front is elevated to near the simulation boundary, reaching a temperature of
$\sim 700\,\mathrm{K}$.

One very interesting feature in this hot-branch case is the Elsasser number profiles. In the thermally ionized midplane region, all Elsasser numbers are $\gtrsim 100$, thus safely approaching the ideal MHD limit (here dominated by the non-dissipative Hall effect). Beyond the FUV front, all Elsasser numbers are again brought to $\gtrsim 10^3$ (dominated by ambipolar diffusion). On the other hand, the upper and lower layers in between (around $z=\pm 4H_0$) are characterized by small $Am\gtrsim 1$.
The impact of this poorly ionized intermediate layer is clearly visible in the $B_y$ profile (also in Figure~\ref{fig:hth}), and more prominently in the relative magnetic fluctuation $\langle\delta B^2\rangle/\langle B^2\rangle$ (Figure~\ref{fig:p4h3f5}, bottom right), where $\delta\boldsymbol{B}\equiv\boldsymbol{B}-\left<\boldsymbol{B}\right>$. Within the midplane region ($|z|\lesssim 3H_0$), there is vigorous MRI turbulence where the magnetic fluctuation dominates the field ($\langle\delta B^2\rangle/\langle B^2\rangle \approx 0.95$ at the midplane). The level of magnetic fluctuation drops significantly as the disk enters the $Am\gtrsim 1$ upper layers.
These results suggest a sandwich-like structure characterized by low turbulence in the upper layers and high turbulence in the midplane: opposite to the conventional scenario of layered accretion \citep{Gammie1996}. It was in fact predicted in the chemistry calculations of Zheng et al. (in preparation) and occurs primarily in cases not far from the threshold surface density of the hot branch. As we increase the disk surface density or the magnetic field, we find that the intermediate cold layer is more strongly heated and better ionized, and the entire disk transitions to the ideal-MHD regime.

The disk wind in the hot state launches from the FUV-ionized atmosphere at $|z| \gtrsim 4H_0$, where the magnetic pressure becomes dominant and creates a field strength plateau. In this region, the gas recouples to the magnetic field and a modest level of turbulent fluctuation resumes. The turbulent nature of the wind can be seen from $\langle\delta B^2\rangle/\langle B^2\rangle$ (Figure~\ref{fig:p4h3f5}, bottom right): it remains above $\sim 0.3$ in the wind-launching region, indicating that the wind is turbulent. In contrast, in the failed hot-start run R0.3-S1-b5-HR, the fluctuation at comparable heights remains well below $\sim 0.1$ (not shown; mainly residual oscillations). The overall structure of the wind (launched from the FUV-ionized atmosphere and dominated by magnetic pressure) is otherwise similar to the cold state.

\subsubsection{Angular Momentum Transport}

There has been growing consensus that disk winds dominate angular momentum transport on the dead-zone side of the DZIB (i.e., in the cold branch). With vigorous MRI turbulence and a turbulent disk wind in the hot branch, our goal here is to determine whether winds or MRI turbulence play the leading role.

For the fiducial run R0.3-S3-b5-HR, the volume-averaged Reynolds and Maxwell $\alpha$ parameters are $\overline{\alpha}_{\mathrm{Rey}} \approx 8.6 \times 10^{-3}$ and $\overline{\alpha}_{\mathrm{Max}} \approx 3.3 \times 10^{-2}$, respectively. Their ratio is consistent with that in standard MRI turbulence in ideal MHD \citep[e.g.,][]{HGB1995}, and the total $\alpha$ is typical for cases with a weak-to-modest level of net vertical magnetic flux \citep{BaiStone2013a}. On the other hand, the wind equivalent $\alpha$ is $\overline{\alpha}_{\mathrm{DW}} \approx 6.7 \times 10^{-4}$ (Table~\ref{tab:paras:hot}). We note that not only the absolute value, but also the sign of $T_{z\varphi}^{\mathrm{Max}}$ fluctuates over the dynamo cycle. The value quoted in the table is time-averaged over the same window as the other quantities (the last three dynamo cycles; Section~\ref{sec:diagn}), roughly reflecting the characteristic level of wind stress, and may be considered as representing the maximum wind efficiency given the fluctuations. Even in this case, we see that the wind gives way to the MRI turbulence as the dominant mechanism driving angular momentum transport.

\begin{figure}[htbp!]
  \centering
    \includegraphics[width=\linewidth]{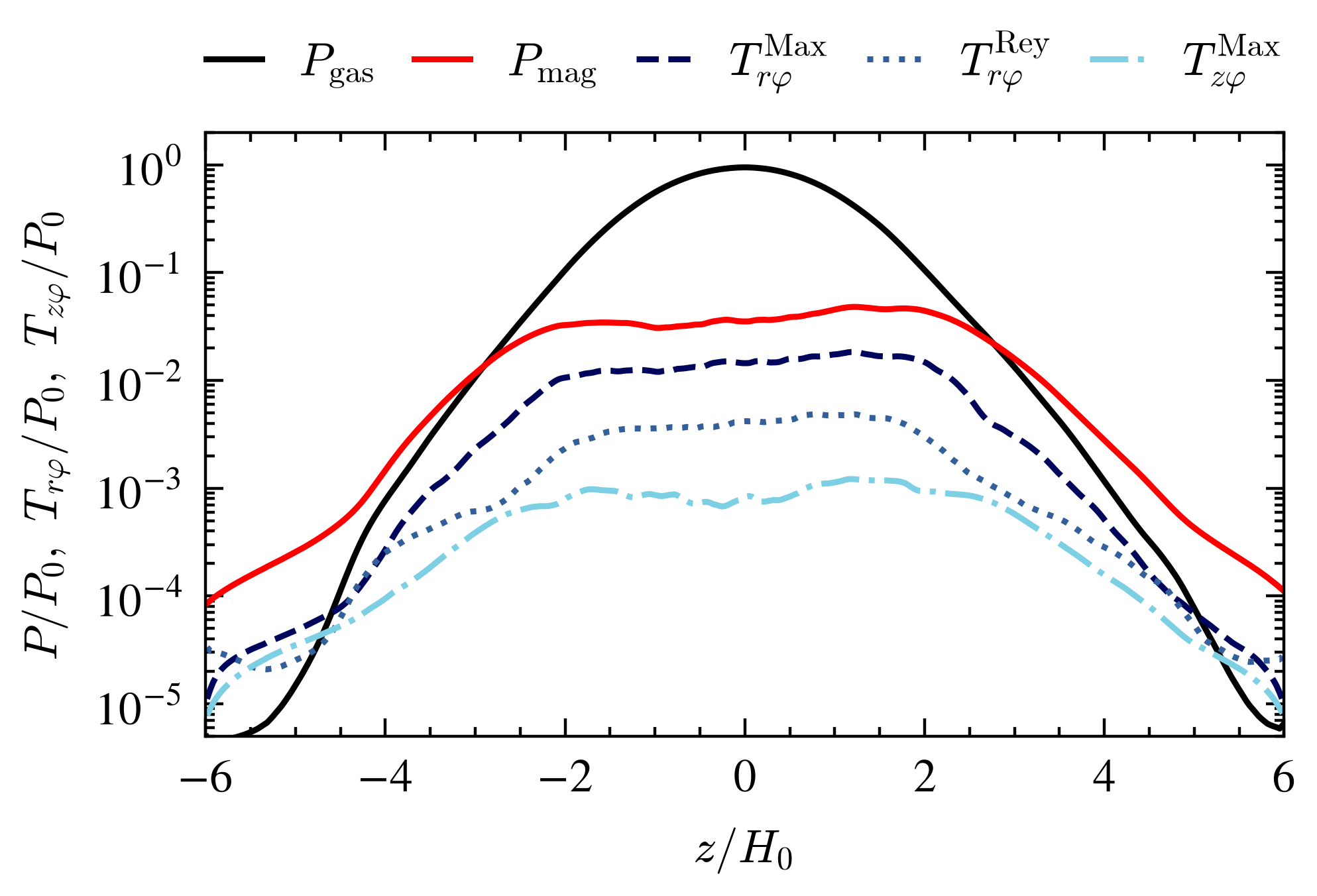}
  \caption{Vertical profile of stress $T_{r\varphi}$ (normalized by $P_0$) for run R0.3-S3-b5-HR, averaged in the $xy$-plane (Section~\ref{sec:diagn}). Black solid: gas pressure; red solid: magnetic pressure; dark-blue dashed: Maxwell stress $T_{r\varphi}^{\mathrm{Max}}$; blue dotted: Reynolds stress $T_{r\varphi}^{\mathrm{Rey}}$; light-cyan dash-dotted: vertical Maxwell stress $T_{z\varphi}^{\mathrm{Max}}$.}
  \label{fig:mr}
\end{figure}

To further account for the uncertainties in the wind base location, we plot the vertical profiles of the radial Reynolds and Maxwell stresses and the vertical Maxwell stress (Figure~\ref{fig:mr}) and calculate the corresponding accretion rates from these profiles. At our fiducial location of 0.3~AU ($R/H_0\approx 25$), the maximum vertical stress across the disk peaks at $\sim 1.2\times10^{-3}$ (in code units), while the radial stress within $|z|\lesssim 2H_0$ always exceeds $\sim 10^{-2}$, dropping to $\sim 3\times10^{-3}$ by $\pm 3H_0$.
Integrating these profiles always yields $\int_{-3H_0}^{3H_0}T_{r\varphi}\dd z \gtrsim RT_{z\varphi}|^{3H_0}_{-3H_0}$, confirming that MRI turbulence dominates angular momentum transport in the hot state.

\subsubsection{Energy Transport}

\begin{figure}[htbp!]
  \centering
  \includegraphics[width=\linewidth]{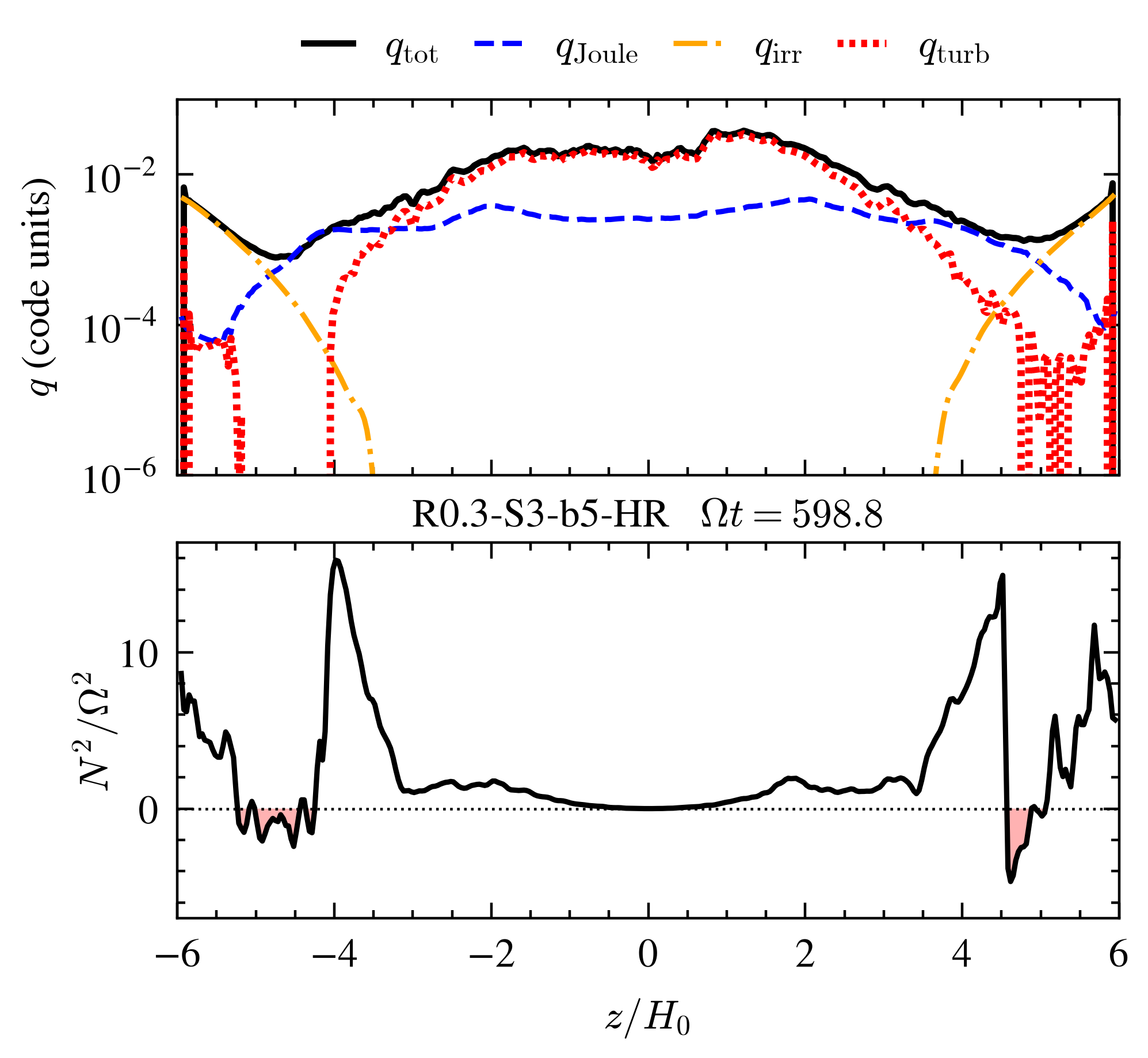}
  \caption{Heating rate decomposition and $N^2/\Omega_{\mathrm{K}}^2$ for run R0.3-S3-b5-HR, using the standard averaging (Section~\ref{sec:diagn}). Top: total (black solid), Joule (blue dashed), irradiation (orange dash-dotted), and turbulent (red dotted) heating; total and turbulent are inferred from Equation~\eqref{eq:energy_balance_simplified}. Bottom: $N^2/\Omega_{\mathrm{K}}^2$ at one snapshot (run and time in the panel title); red shading: $N^2<0$.}
  \label{fig:heat3f4}
\end{figure}

For cases that ultimately sustain the MRI, strong turbulent heating significantly alters the vertical temperature structure (Figure~\ref{fig:heat3f4}). The temperature remains elevated within $|z| \lesssim 2.5H_0$ and drops rapidly to low values by $\sim 4H_0$, beyond which the profile resembles that of the cold branch. To investigate the heating sources underlying this structure, we decompose the total energy budget using Equation~\eqref{eq:energy_balance_simplified} into irradiation, Joule, and turbulent components. We note that due to numerical errors in this post-processing step, the inferred turbulent heating may be slightly negative in localized regions, which does not affect the qualitative conclusions. In these regions, $q_{\mathrm{turb}}$ is small in magnitude, and its negative values likely result from cancellation errors in this residual-based diagnosis.

The results show that each heating component dominates in a distinct vertical zone. Irradiation heating $q_{\mathrm{irr}}$ is confined to the uppermost disk surfaces ($|z| \gtrsim 4H_0$) and decays rapidly with depth as the optical depth increases. Joule heating $q_{\mathrm{Joule}}$, arising from the dissipation of non-ideal MHD currents, is significant over a broad vertical extent within $|z| \lesssim 4H_0$ and maintains a relatively flat profile of $\sim 10^{-3}$--$10^{-2}$ (in code units). Turbulent heating $q_{\mathrm{turb}}$ dominates in the well-ionized midplane ($|z| \lesssim 3H_0$), increasing toward $z=0$ where it exceeds $4\times10^{-2}$, and drops sharply at $|z| \sim 3H_0$ as the MRI is
weakened or suppressed in the $Am\sim 1$ layer or magnetically dominated disk surface.

We note that with explicit magnetic diffusion, dissipation of magnetic energy (regardless of whether it is turbulent or not) is entirely counted as Joule heating, whereas dissipation of (turbulent) kinetic energy is counted as turbulent heating. Overall, we see that dissipation of turbulent kinetic energy is the most significant heating source in the bulk disk $|z|\lesssim 3H_0$. The dissipation rate is consistent with a simple order-of-magnitude estimate of $q_{\mathrm{turb}}\sim\rho\delta v^2\Omega_{\mathrm{K}}$ with velocity fluctuation $\delta v\sim0.2c_s$. Magnetic energy dissipation takes over toward higher altitudes, which become magnetically dominated. Irradiation dominates at the disk surface.
We further find that the relative sizes of these zones are sensitive to the surface density, as higher $\Sigma$ enhances turbulent heating and progressively reduces the Joule-dominated region (see Section~\ref{sec:para}).

The bottom panel of Figure~\ref{fig:heat3f4} shows the squared Brunt--V\"{a}is\"{a}l\"{a} frequency, computed from the averaged stratification as $N^2=\Omega_{\mathrm{K}}^2 z\,(\gamma^{-1}\,\partial\ln \left<P\right>/\partial z-\partial\ln\left<\rho\right>/\partial z)$, which diagnoses the local convective stability: positive (negative) $N^2$ corresponds to convectively stable (unstable) stratification. Throughout most of the disk $N^2$ is positive, and only weakly so near the midplane; the vigorous midplane turbulence is therefore powered by the MRI rather than by thermal convection. Small patches of negative $N^2$ (shaded in red) appear only near $|z|\sim 4$--$5H_0$, just outside the strongly stable peaks, at the interface with the magnetically dominated surface layers. These patches are narrow and lie at low density, so they contain little mass and are unlikely to play a dynamical role.

\begin{figure}[htbp!]
\centering
\includegraphics[width=\linewidth]{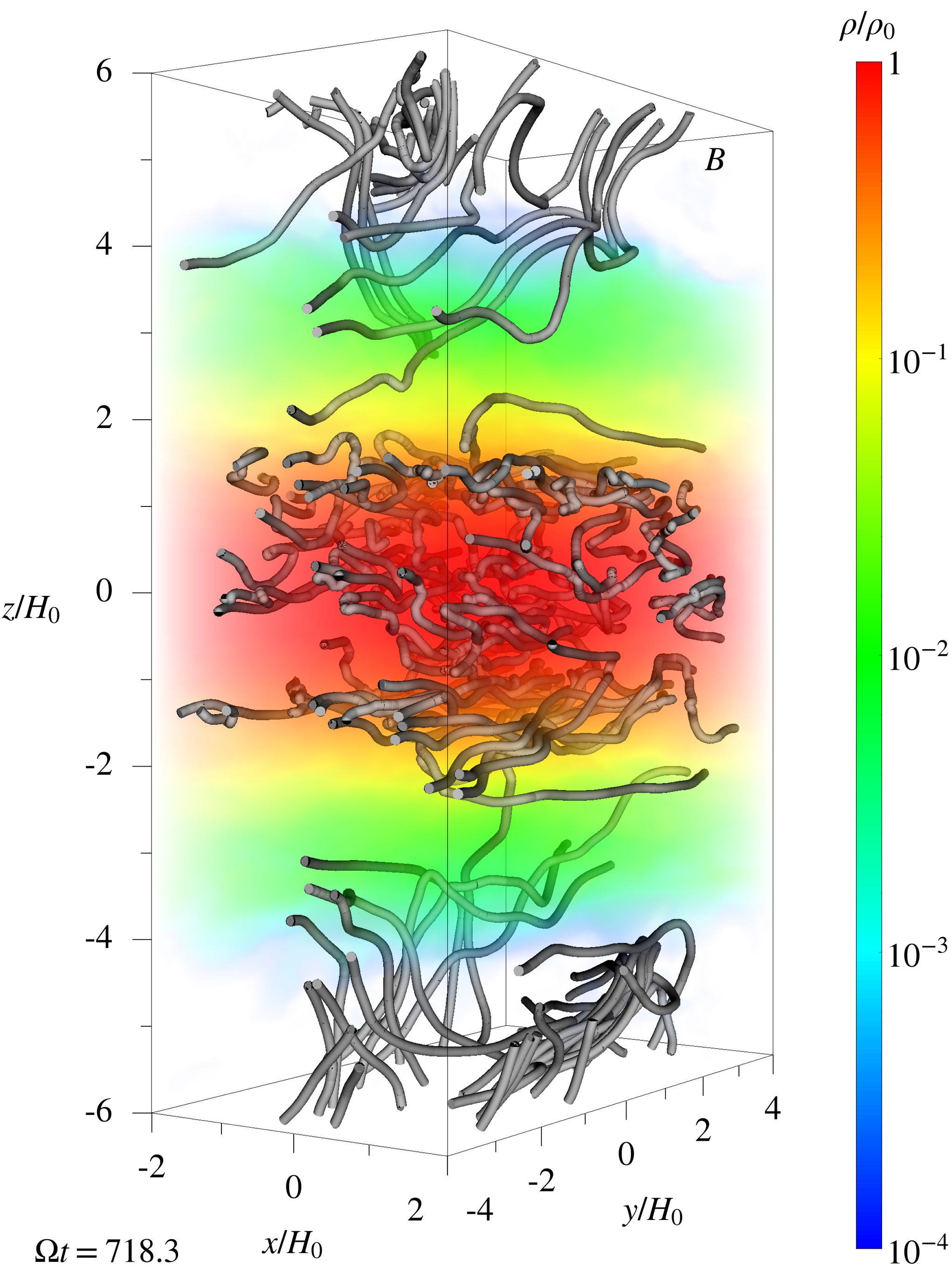}
\caption{Three-dimensional visualization of the saturated state of run R0.3-S3-b5-HR. Gray tubes: sampled magnetic field lines seeded near the midplane ($|z|\lesssim2H_0$) and at the vertical boundaries; color: $\rho/\rho_0$. $x$, $y$, and $z$ are radial, azimuthal, and vertical, in units of $H_0$.}
\label{fig:hot3d}
\end{figure}

Figure~\ref{fig:hot3d} shows the three-dimensional structure of the saturated state. The field lines seeded near the midplane are sheared into a nearly azimuthal, tangled configuration confined to the turbulent disk body, while those in the disk atmosphere remain nearly vertical with only slight distortions, as expected for the net vertical flux threading the weakly coupled surface layers.

\section{Parameter Variations} \label{sec:para}

In this section, we examine how the results depend on the numerical and physical parameters of the model.

The parameter scan consists of two groups. The first (numerical) group varies the grid resolution and the reduced speed of light around the fiducial run R0.3-S3-b5-HR to test the robustness of our results. The second (physical) group varies one parameter at a time from the fiducial values---the net vertical field strength ($\beta_m=10^4$ and $10^5$), the initial surface density ($\Sigma_0=(0.3, 1, 3, 10)\times10^3\,\mathrm{g\,cm^{-2}}$), and the orbital radius ($R=0.1$, $0.3$, and $1.0$~AU)---and includes runs that fail to sustain the MRI, thereby bracketing the threshold surface density; the dependence of the results on the orbital radius is examined together with the S-curve in Section~\ref{sec:scurve}. We focus on the hot branch throughout; the cold-branch runs, required for the S-curve discussion, are covered separately in Section~\ref{sec:cold:runs}.

\subsection{Numerical Parameters}

\subsubsection{Resolution Study}\label{sec:resolution}

While higher resolution provides greater accuracy, it also imposes substantial computational costs for large parameter spaces. Therefore, we compare our standard HR runs ($30/H_0 \times 15/H_0 \times 30/H_0$) to LR runs ($16/H_0 \times 8/H_0 \times 16/H_0$). We consider the resolution impact acceptable if the following three conditions are met: (i) The maintenance or suppression of the MRI is not altered by resolution (unless the discrepancy occurs exactly at the thermal instability threshold); (ii) When both resolutions yield the same MRI state, the midplane temperature measurements show no significant differences; (iii) For MRI-sustaining runs, the high-resolution runs satisfy the quality-factor criteria for well-developed MRI turbulence ($Q_z \gtrsim 10$, $Q_y \gtrsim 20$, and $\alpha_{\mathrm{mag}} \approx 0.3$--$0.4$; \citealt{Hawley2011}). The ratios $B_x^2/B_y^2$ and $B_z^2/B_x^2$, listed for completeness in Table~\ref{tab:convergence}, show no systematic trend with resolution.

Comparative tests confirm that no simulation pairs exhibit a transition in MRI activity solely due to resolution changes. The average relative difference in midplane temperature between the HR and LR groups is only $0.9\%$, with a maximum of $2.1\%$ in MRI-suppressed pairs and $1.4\%$ in MRI-sustaining pairs. Qualitative comparison of the vertical profiles during the quasi-steady state also reveals no significant discrepancies. This resolution convergence is further supported by the quality metrics defined in \citet{Hawley2011} (listed in Table~\ref{tab:convergence}; criteria in Section~\ref{sec:resolution}): the HR runs meet the criteria, while the LR runs are marginally resolved but still capable of sustaining robust turbulence. Overall, the LR simulations produce physically consistent results without altering our conclusions. Therefore, we employ low-resolution runs to supplement the parameter variation study, allowing us to explore a broader parameter space at manageable computational costs.

\begin{table}[htb!]
    \centering
    \begin{tabular}{cccccc}
    \hline
     Run & $Q_z$ & $Q_y$ & $\alpha_{\mathrm{mag}}$ & $B_x^2/B_y^2$ & $B_z^2/B_x^2$ \\
     \hline
     R0.3-S10-b5-HR & 14 & 60 & 0.40 & 0.13 & 0.43 \\
     \hline
     R0.3-S10-b5-LR & 6.5 & 35 & 0.35 & 0.085 & 0.44 \\
     \hline
     R0.3-S3-b5-HR & 17 & 70 & 0.39 & 0.13 & 0.44 \\
     \hline
     R0.3-S3-b5-LR & 6.1 & 34 & 0.32 & 0.079 & 0.43 \\
     \hline
     R0.3-S10-b4-HR & 29 & 117 & 0.40 & 0.16 & 0.47 \\
     \hline
     R0.3-S10-b4-LR & 15 & 83 & 0.30 & 0.10 & 0.49 \\
     \hline
     R0.3-S3-b4-HR & 26 & 106 & 0.40 & 0.15 & 0.47 \\
     \hline
     R0.3-S3-b4-LR & 10 & 55 & 0.36 & 0.11 & 0.46 \\
     \hline
     R0.3-S1-b4-HR & 19 & 71 & 0.42 & 0.15 & 0.50 \\
     \hline
     R0.3-S1-b4-LR & 8.8 & 40 & 0.37 & 0.10 & 0.53 \\
    \hline
    \end{tabular}
    \caption{Convergence metrics for MRI turbulence. Metrics are defined in \citet{Hawley2011} and averaged within $|z| \leq 2H_0$ (Section~\ref{sec:diagn}); the ratios $B_x^2/B_y^2$ and $B_z^2/B_x^2$ are listed for completeness.}
    \label{tab:convergence}
\end{table}

\subsubsection{Varying the Reduced Speed of Light}

Although the reduced speed of light approximation theoretically preserves the steady state, it is important to verify its impact in our turbulent, statistically steady simulations. We select the R0.3-S3-b5-HR hot-branch run as our baseline because it represents the critical surface density threshold for sustaining the MRI turbulence.

Two approaches can be employed to test this parameter: running a simulation from scratch with an altered $\hat{c}$, or restarting from an existing steady state and evolving for an additional 10 orbits with a modified $\hat{c}$. Because we are primarily concerned with whether the final state is sustained rather than the transient evolution, we adopt the second, more computationally efficient method.

\begin{figure}[htbp!]
  \centering
    \includegraphics[width=\linewidth]{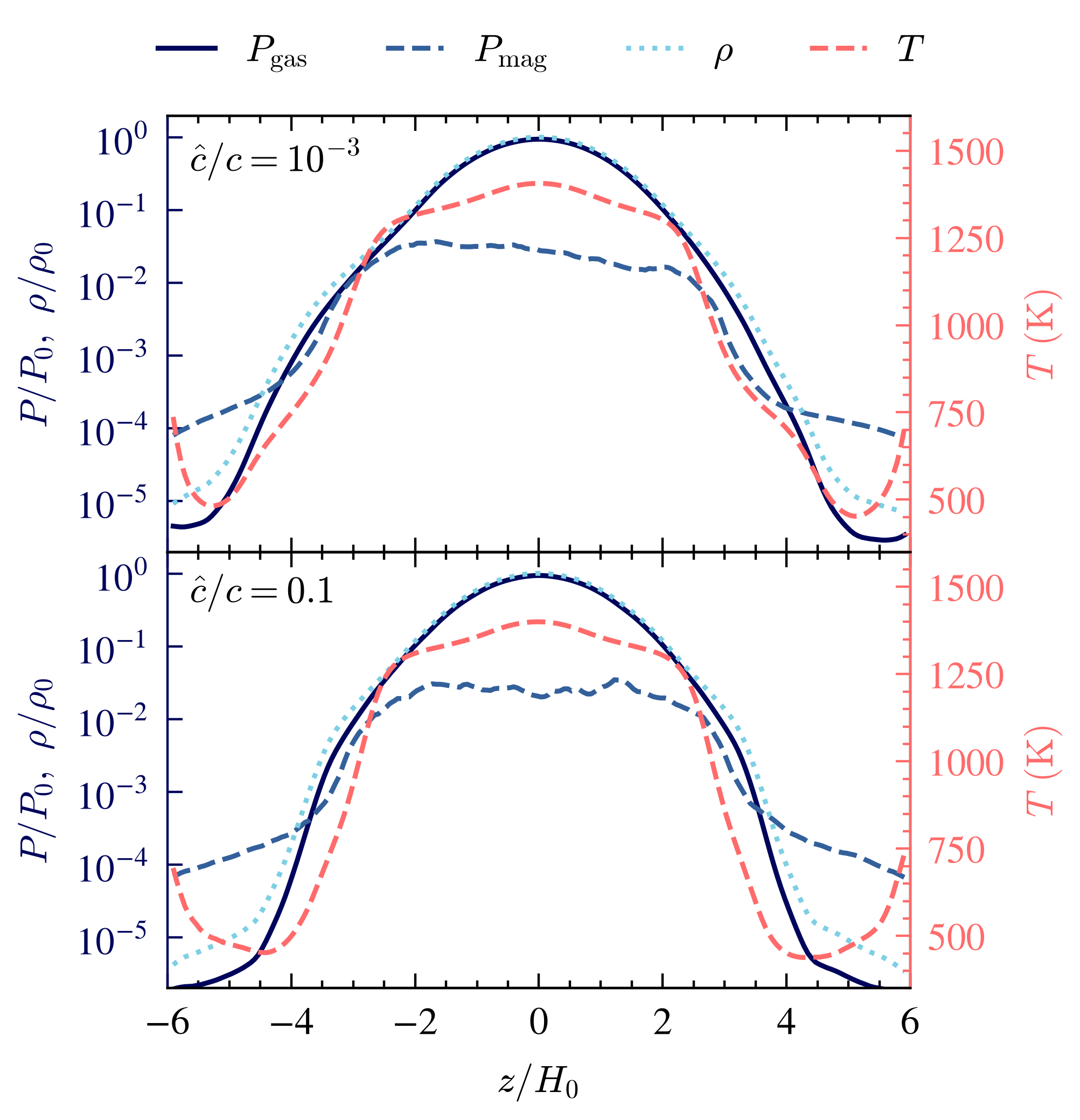}
  \caption{Influence of the reduced speed of light on the vertical disk structure. Top: $\hat{c}/c=10^{-3}$; bottom: $0.1$. All quantities are averaged over the $xy$-plane (Section~\ref{sec:diagn}). Red dashed: temperature; cyan dotted: gas density; blue dashed: magnetic pressure; dark-blue solid: gas pressure.}
  \label{fig:varc}
\end{figure}

\begin{figure}[htbp!]
\centering
\includegraphics[width=\linewidth]{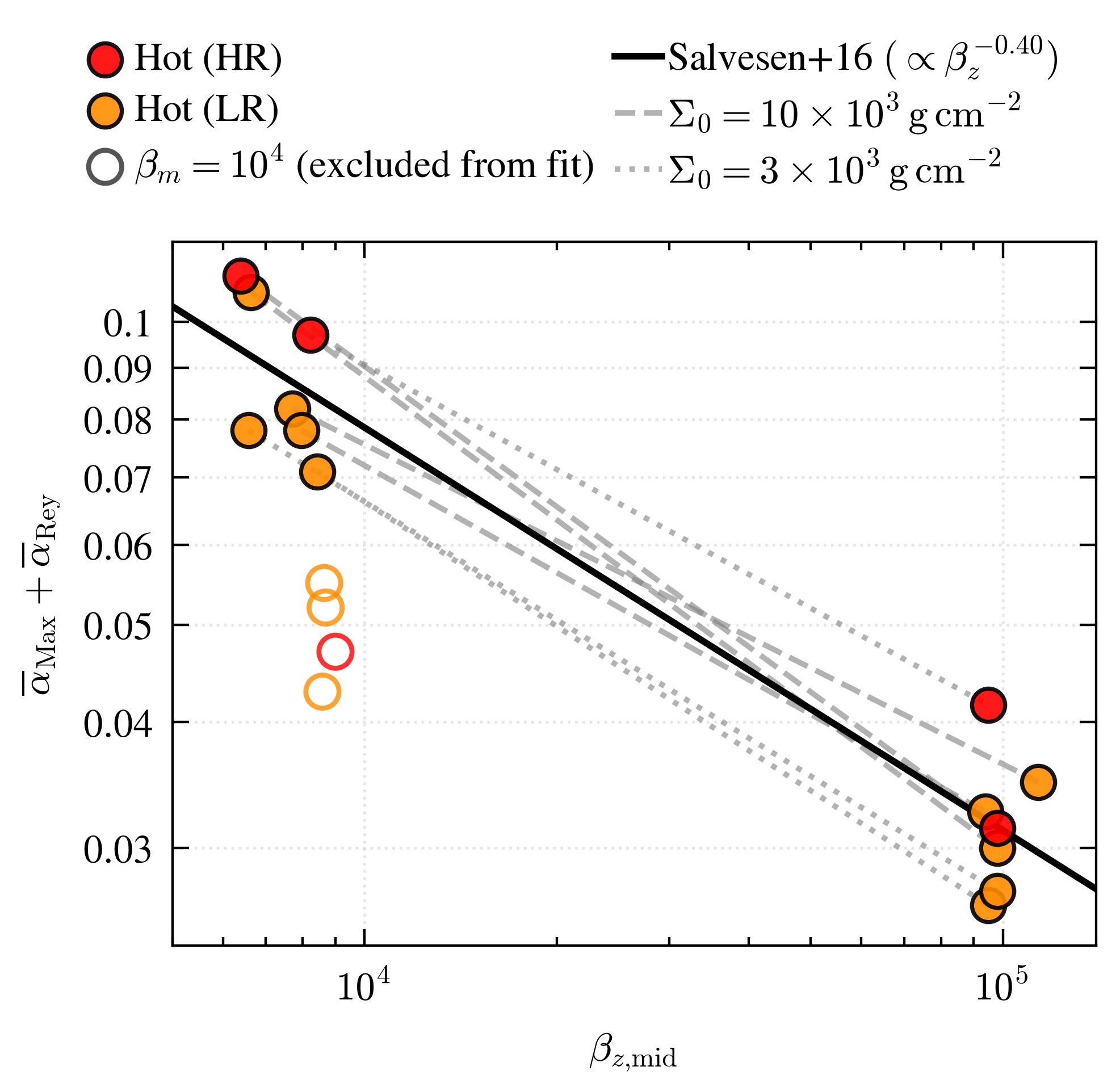}
\caption{Stress--flux relation of the hot-branch runs: $\overline{\alpha}_{\mathrm{Max}}+\overline{\alpha}_{\mathrm{Rey}}$ (volume-averaged between the FUV ionization fronts) vs.\ $\beta_{z,\mathrm{mid}}=2\langle P\rangle/\langle B_z\rangle^2$ at the midplane. Filled circles: the 14 runs forming pairs differing only in $\beta_m$ (red: HR; orange: LR), connected by gray lines (dashed: $\Sigma_0=10\times10^3\,\mathrm{g\,cm^{-2}}$; dotted: $3\times10^3\,\mathrm{g\,cm^{-2}}$). Solid black: \citet{Salvesen2016} scaling, $\alpha\propto\beta_z^{-0.40}$. Open circles: the four unpaired $\beta_m=10^4$ runs (red: HR; orange: LR), excluded from the fit.}
\label{fig:betaz}
\end{figure}

We conduct tests for $\hat{c}/c = \{10^{-3}, 0.1\}$; the resulting vertical profiles are shown in Figure~\ref{fig:varc}. We see no observable changes in the midplane properties or overall disk structure other than a small level of fluctuations in the MRI turbulence, confirming that our fiducial choice of the reduced speed of light does not bias the physical results.

\subsection{Varying Net Vertical Field and Surface Density}

To investigate the impact of the net vertical magnetic field strength, we compare cases where the plasma beta parameter $\beta_m$ is changed from $10^5$ to $10^4$ while keeping all other parameters constant. Altering the field strength affects the system in two primary ways:
First, a stronger magnetic field
can lead to stronger MRI turbulence and hence more dissipation, thereby reducing the threshold surface density to sustain the MRI turbulence.
This is best seen by
comparing simulations R0.3-S1-b5-HR and R0.3-S1-b4-HR, where, with the stronger field, turbulence can be sustained at lower surface densities. Second, for states that do sustain the MRI, a stronger field enhances the angular momentum transport efficiency and increases the accretion rate.

For context, \citet{Salvesen2016} found in ideal-MHD isothermal shearing-box simulations with net vertical flux that the stress--flux relation follows $\alpha\propto\beta_z^{-0.4}$ over $\beta_{z,\mathrm{mid}}\sim 10^4$--$10^5$ (here $\beta_z\equiv2P/B_z^2$), while \citet{BaiStone2013a} reported a steeper decline ($\alpha\propto\beta_z^{-0.78}$ in the total stress) extending to stronger fields, $\beta_z\sim 10^3$. In our hot-branch runs, fitting the 14 runs that form pairs differing only in $\beta_m$ gives $(\overline{\alpha}_{\mathrm{Max}}+\overline{\alpha}_{\mathrm{Rey}})\propto\beta_{z,\mathrm{mid}}^{-0.40\pm0.03}$. The remaining four $\beta_m=10^4$ runs, which lack a $\beta_m=10^5$ counterpart, are overplotted for reference but excluded from the fit; they lie systematically below the relation and are the runs closest to the threshold surface density of Equation~\eqref{eq:sigma_th}, suggesting that the stress is suppressed as the threshold is approached.

\begin{figure}[htbp!]
  \centering
    \includegraphics[width=\linewidth]{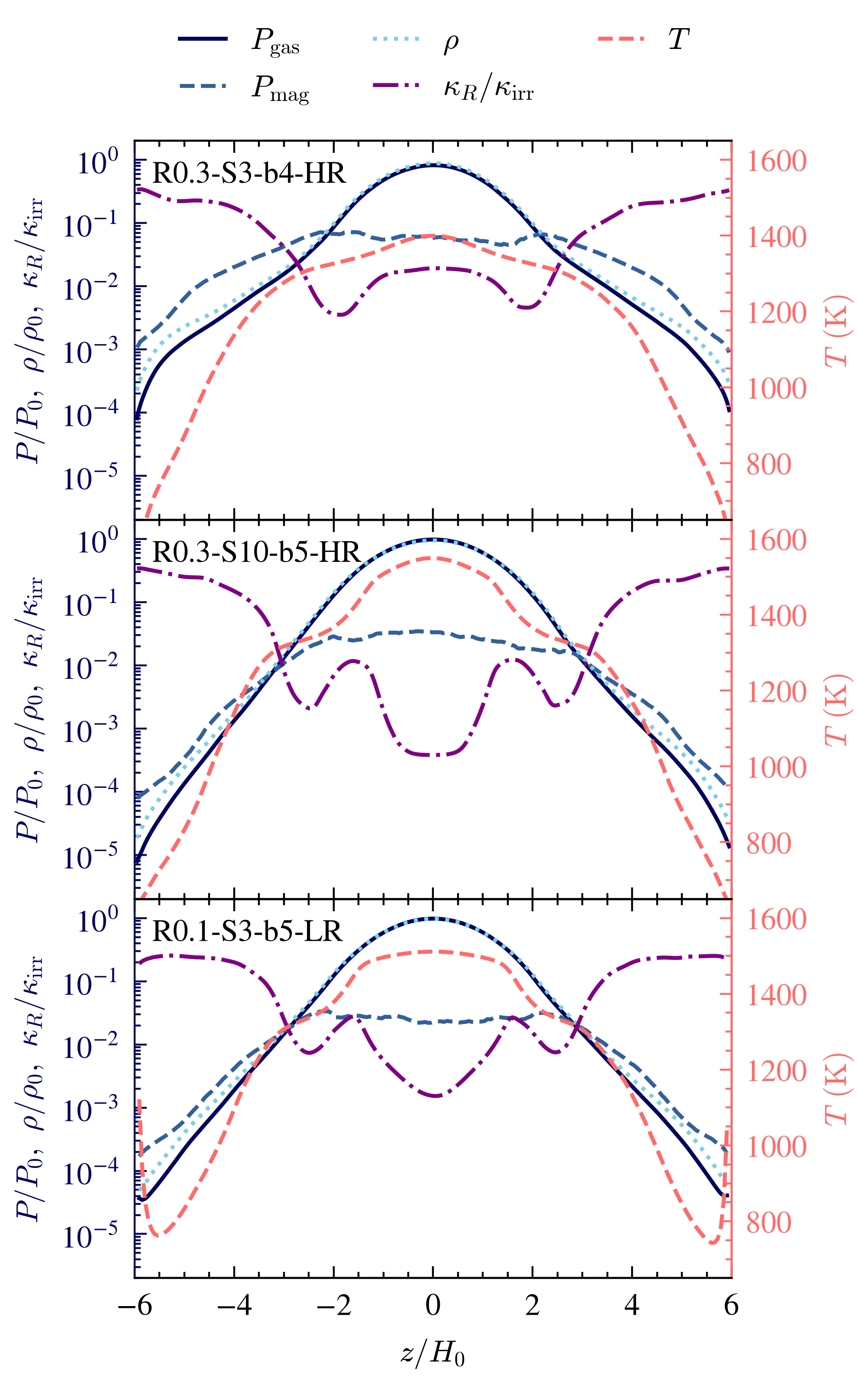}
  \caption{Vertical structure of three representative hot-branch runs: R0.3-S3-b4-HR ($\beta_m=10^4$, top), R0.3-S10-b5-HR (higher surface density, middle), and R0.1-S3-b5-LR (smaller orbital radius, bottom). All quantities are averaged over the $xy$-plane (Section~\ref{sec:diagn}). Colors and line styles are the same as in Figure~\ref{fig:varc}; purple dash-dotted: $\kappa_{\mathrm{R}}/\kappa_{\mathrm{irr}}$.}
  \label{fig:p3f4}
\end{figure}

Despite the enhanced accretion (and thus turbulent heating), a stronger magnetic field does not always elevate the peak midplane temperature (Table~\ref{tab:paras:hot}). Instead, it tends to expand the vertical extent of the high-temperature region. For example, in R0.3-S3-b5-HR (Figure~\ref{fig:p4h3f5}), the 1250 K isotherm extends to $|z| \sim 2.8H_0$, whereas in the stronger-field case R0.3-S3-b4-HR, it reaches $|z| \sim 4.2H_0$ (Figure~\ref{fig:p3f4}).

This saturation can be understood as a dust-opacity thermostat. As $T$ rises beyond $\sim 1300$~K, dust sublimation drives $\kappa_{\mathrm{R}}$ down by two to three orders of magnitude in our opacity table, as also shown by the measured $\kappa_{\mathrm{R}}/\kappa_{\mathrm{irr}}$ profiles in Figure~\ref{fig:p3f4} (purple lines). The reduced opacity makes radiative diffusion more efficient, so the hot interior settles into a nearly isothermal state: additional heating can no longer raise $T_{\mathrm{mid}}$ efficiently and instead expands the vertically extended hot region. As a result, the measured $T_{\mathrm{mid}}$ of the hot branch stays close to the local sublimation temperature, nearly independent of the magnetic field strength (e.g., $\approx 1270$--$1480$~K at 0.3~AU for $\beta_m=10^4$ and $10^5$).

As surface density increases,
the disk becomes more optically thick to retain the heat from turbulent dissipation, leading to a slightly hotter midplane approaching $1500\,\mathrm{K}$ and stronger MRI activity. The high-temperature region also extends to several scale heights before falling off, and stellar irradiation becomes largely negligible.

\subsection{The Cold Branch Runs}\label{sec:cold:runs}

In contrast to the hot branch, the cold-branch structure is insensitive to surface density: turbulent heating is negligible in all our cold-branch runs, the midplane is dominated by Joule heating, and the surface by irradiation (Table~\ref{tab:paras:cold}). The only notable exception is at $R=0.1\,\mathrm{AU}$, where the cold-branch midplane temperature slightly decreases with increasing surface density, a consequence of the thermal structure being modified by the wind that is launched around $z=\pm 2H_0$.\footnote{Consider a gas parcel originating near the disk midplane that is eventually advected outward with the wind. Within $|z|\lesssim 2.2H_0$, the magnetic field is nearly straight and Joule heating is negligible; since stellar irradiation cannot penetrate to the midplane, the parcel undergoes adiabatic expansion and cools. Between $|z|\approx 2.2H_0$ and $3.2H_0$, the field begins to bend, initiating Joule heating that temporarily raises the parcel temperature. As the vertical expansion further accelerates, Joule heating can no longer counteract adiabatic cooling, and the temperature drops again until stellar irradiation becomes the dominant heat source.}
Such behavior arises from the self-consistent coupling between non-ideal MHD effects and thermodynamics, and is most pronounced at high surface densities (where large optical depths delay thermal equilibrium) and small orbital radii.

\section{The S-curve and Physical Implications}\label{sec:scurve}

\begin{figure*}[htbp!]
  \centering
  \includegraphics[width=\linewidth]{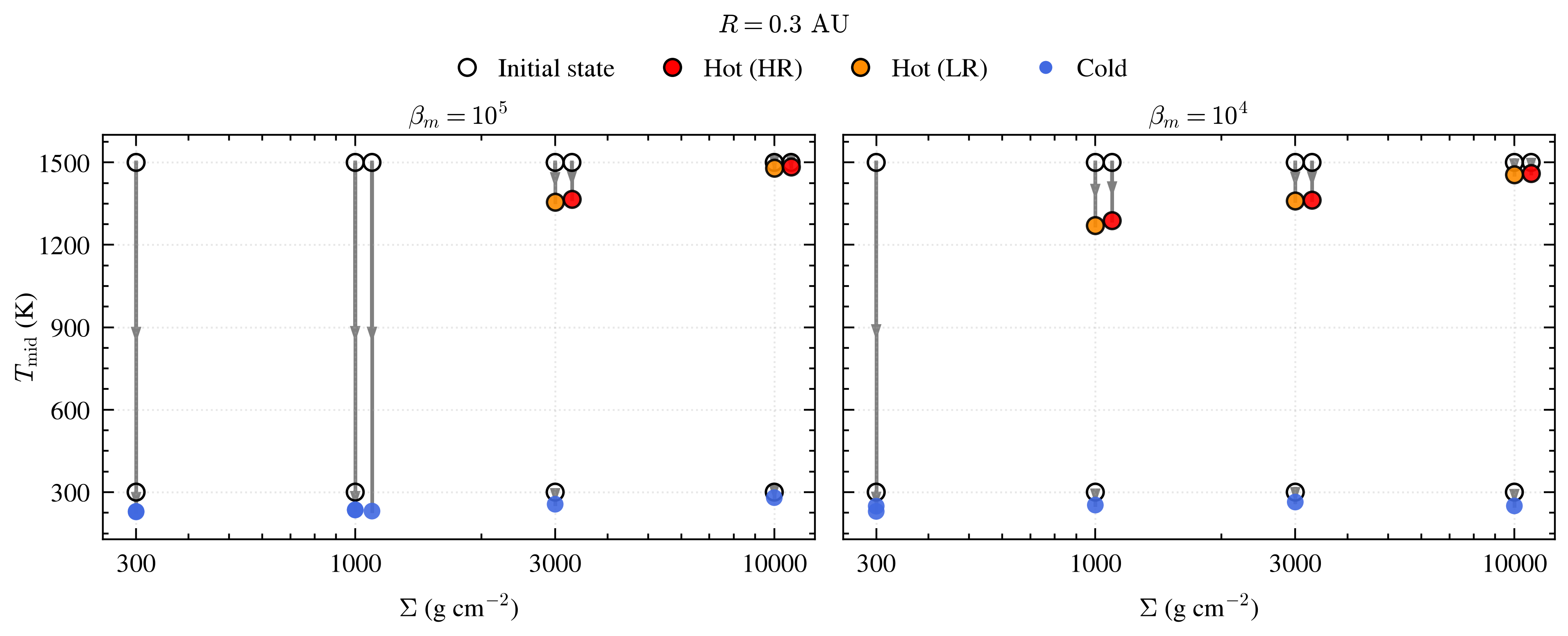}
  \caption{S-curves at $R=0.3\,\mathrm{AU}$. Left: hot and cold starts with $\beta_m=10^5$ and $44{,}721$; right: $10^4$ and $4{,}472.1$. Open circles: initial states; filled circles: final states (red: HR; orange: LR; blue: cold). HR points are slightly offset for visibility; gray arrows connect initial to final states.}
  \label{fig:s0.3}
\end{figure*}

In this section, we quantitatively map the conditions to sustain the MRI turbulence onto the S-curve, as anticipated from the thermal instability outlined in Section~\ref{sec:intro}. More specifically, we identify, at a given disk radius, the equilibrium midplane temperature as a function of surface density $\Sigma$. The disk is expected to be thermally unstable when there exist two equilibrium states (hot state and cold state) at a given $\Sigma$.

\subsection{The Turning Point}
When visualized in the surface density--midplane temperature diagram (Section~\ref{sec:diagn}) under thermal equilibrium,
the data points are expected to lie on an ``S''-shaped curve: one stable hot branch, one stable cold branch, and a (hypothetical) unstable intermediate branch connecting the two. Since we consider only quasi-steady states obtained from our simulations---where the disk is either laminar or turbulence-saturated---the middle branch is not captured in this work.

The S-curve results for initial plasma beta values of $\beta_m=10^4$ and $\beta_m=10^5$ at $R=0.3\,\mathrm{AU}$ are presented in Figure~\ref{fig:s0.3}. All simulated points satisfy the Toomre criterion, $Q_{\mathrm{T}}\equiv c_s\Omega_{\mathrm{K}}/(\pi G\Sigma)>2$, ensuring gravitational stability. The corresponding S-curves at $R=0.1\,\mathrm{AU}$ and $1.0\,\mathrm{AU}$ are presented in Appendix~\ref{app:full} (Figure~\ref{fig:s0.1}). All cold starts converge to the cold branch with only modest temperature changes (because the cooling time exceeds the simulation time). Hot starts, however, are divided based on surface density: disks with sufficiently large $\Sigma$ maintain the hot branch, while those with lower $\Sigma$ cool down to the cold branch. In the figure we plot both LR results and HR results (with a small horizontal offset for better visibility). The coincidence of LR and HR data points again validates that our LR simulations are sufficiently accurate.

Notably, within the surface density range of our fiducial model, the right turning point of the S-curve does not emerge. At high surface densities, the disk becomes so optically thick that the midplane is entirely shielded from stellar irradiation. Moreover, while there is Joule heating, it is primarily concentrated in the better-ionized disk upper layers and contributes negligibly to enhancing the midplane temperature \citep{ShojiMori2019}. Therefore, starting from the cold branch, it is not possible for the midplane to be heated to the ionization temperature. This is a key difference from phenomenological models adopting $\alpha$-viscosity \citep[e.g.,][]{Latter2012}, where increasing the surface density will always enhance midplane temperature due to effective viscous heating, eventually leading to the other turning point. The absence of this turning point in our simulations raises the question of whether the thermal instability we identify here can trigger a hysteresis cycle. On the other hand, we note that the maximum surface density investigated here already approaches the threshold for gravitational instability. While self-gravity is not included in this study, we expect that a complete characterization of the right turning point must incorporate gravitational instability.

The turning point on the hot branch sets the surface density threshold ($\Sigma_{\mathrm{th}}$) for MRI-active states, effectively determining the location of the dead zone inner boundary. The MRI can only be sustained if the disk surface density exceeds this threshold. Due to high computational costs, we cannot determine an exact threshold but instead constrain its range. The ranges of $\Sigma_{\mathrm{th}}$ for the considered radii ($R=0.1$, $0.3$, and $1.0\,\mathrm{AU}$) and $\beta_m$ values ($10^4$ and $10^5$) are listed in Table~\ref{tab:turning}. We also calculate the viscous and wind-driven accretion rates for the hot state closest to (just above) the threshold as a reference.

\begin{figure}[tbp]
  \centering
    \includegraphics[width=\linewidth]{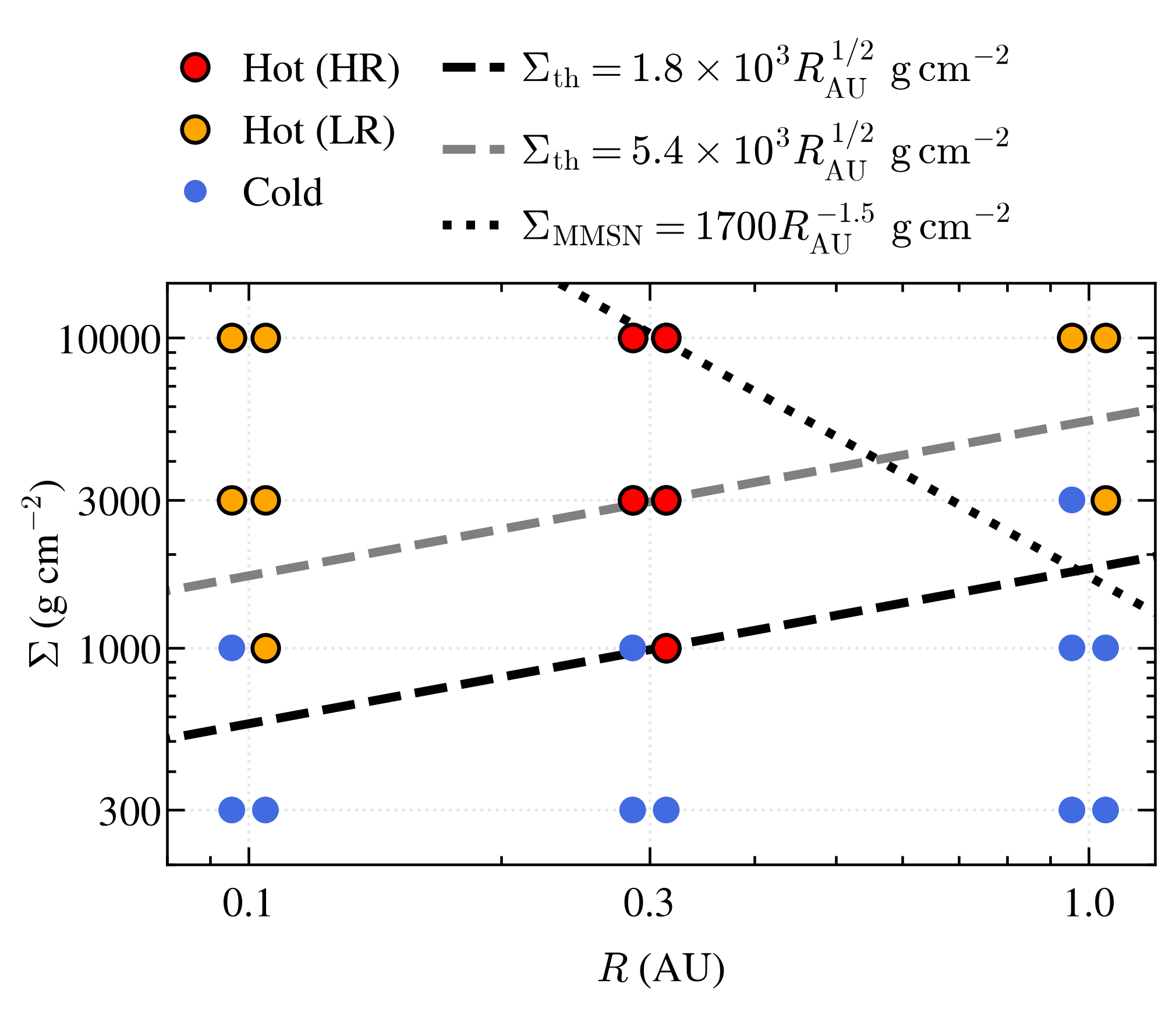}
  \caption{MRI-active and MRI-suppressed states in the $\Sigma$--$R$ parameter space. Red, orange, and blue filled circles: hot HR, hot LR, and cold states, respectively. Data for $\beta_m=10^5$ (left) and $10^4$ (right) are horizontally offset for visibility. Black and gray dashed lines: threshold fits for $\beta_m=10^4$ and $10^5$ ($\Sigma_{\mathrm{th}}\propto R^{1/2}$; Section~\ref{sec:scurve}). Black dotted line: MMSN profile.}
  \label{fig:sigvsr}
\end{figure}

A stronger magnetic field (smaller $\beta_m$) reduces $\Sigma_{\mathrm{th}}$ because stronger MRI generates more intense turbulent heating, which can balance radiative cooling to stay hot at a lower surface density. A smaller $R$ similarly favors the hot branch: at a constant $\beta_m$, the saturated $\alpha$ varies only by a factor of a few with radius ($\overline{\alpha}_{\mathrm{Rey}}+\overline{\alpha}_{\mathrm{Max}}\approx 0.027$--$0.042$ for $\beta_m=10^5$ and $\approx 0.045$--$0.111$ for $\beta_m=10^4$; Table~\ref{tab:paras:hot}); thus, at a given surface density, turbulent heating (which scales with $\Omega_{\mathrm{K}}$) increases while the disk optical depth (and the cooling efficiency) remains unchanged. Both trends are clearly shown in Figure~\ref{fig:sigvsr}, which maps the $\Sigma-R$ parameter space where the MRI is sustained. Red and orange dots denote HR and LR hot branch states, respectively, while blue dots denote cold branch states. Data points for $\beta_m=10^5$ (to the left) and $10^4$ (to the right) are slightly offset horizontally for clarity. We approximately estimate reference scaling relations between the threshold surface density and radius (the exponent is fixed to $R^{1/2}$; only the normalization is adjusted): $\Sigma_{\mathrm{th}} \approx 4900\,R_{\mathrm{AU}}^{1/2}\,\mathrm{g\,cm^{-2}}$ for $\beta_m=10^5$ and $\Sigma_{\mathrm{th}} \approx 1600\,R_{\mathrm{AU}}^{1/2}\,\mathrm{g\,cm^{-2}}$ for $\beta_m=10^4$, where the threshold lines are placed with a 10\% margin below the lowest hot-branch data points to account for the sparse sampling in $\Sigma$. For the minimum mass solar nebula (MMSN) surface density profile, we estimate that the dead zone inner boundary lies between $0.3$ and $1.0\,\mathrm{AU}$.

\begin{figure}[htbp!]
  \centering
    \includegraphics[width=\linewidth]{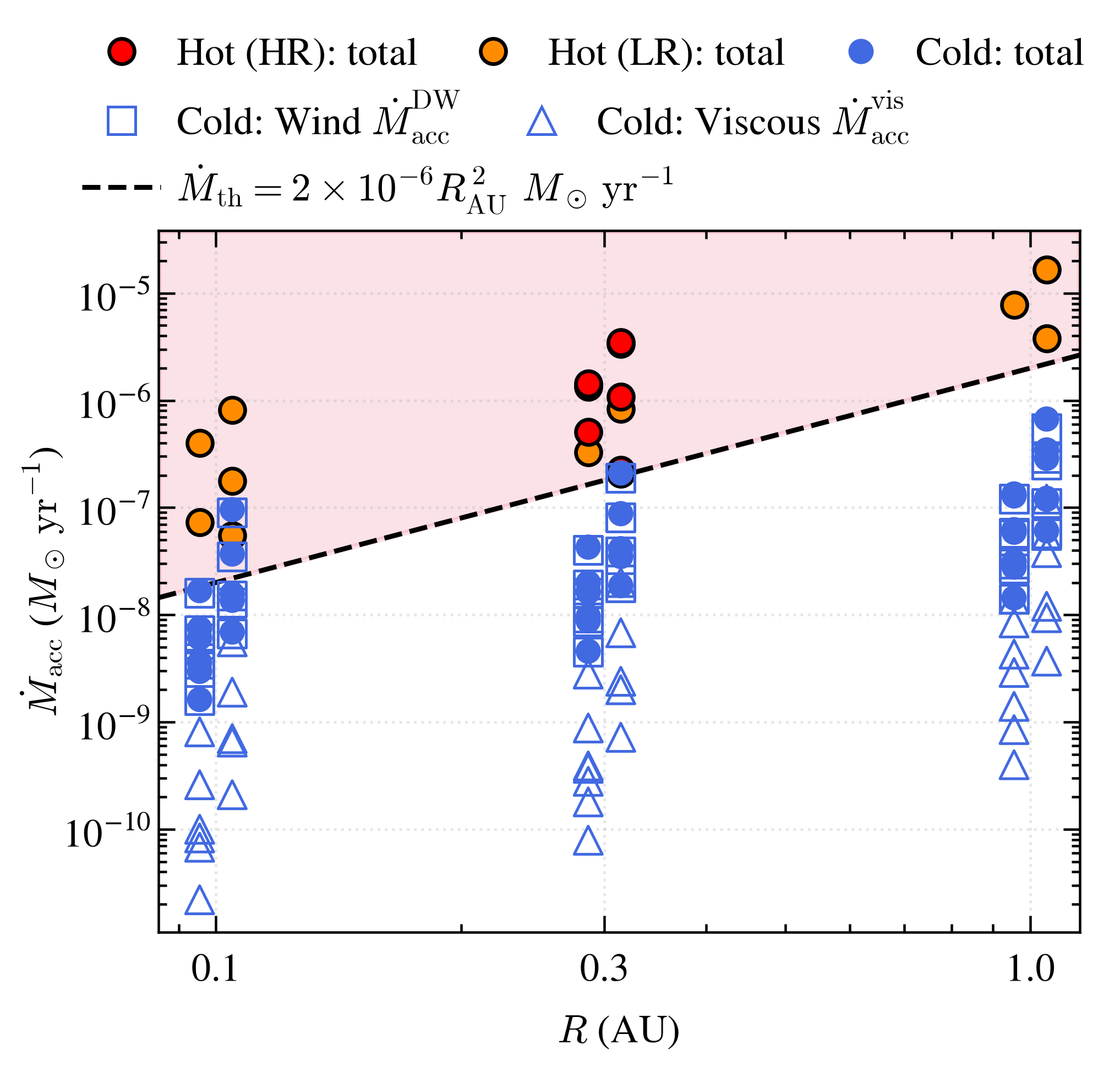}
  \caption{Accretion rates as a function of radius for all final states; data for $\beta_m=10^5$ and $10^4$ are horizontally offset. Filled circles: total rates (red: HR; orange: LR; blue: cold). Hollow squares and triangles: wind and viscous contributions for cold states. Black dashed line: hot-branch threshold; light-red shading: hot-branch regime.}
  \label{fig:mdotvsr}
\end{figure}

\subsection{The Accretion Rate}

We now examine the accretion rates, which are directly observable and control disk structure and evolution. At a given surface density above the threshold, the hot and cold states on the S-curve show a substantial mismatch in accretion rate, typically by more than an order of magnitude. Here, we simply plot
the accretion rates calculated for all final states across both branches in Figure~\ref{fig:mdotvsr}. For hot states, we only plot the total accretion rate (dominated by viscous transport); for cold states, we additionally plot the individual contributions from disk winds (hollow squares) and
viscous (radial Maxwell) stress (hollow triangles). Naturally, higher accretion rates correspond to higher surface density or a stronger net vertical magnetic field. As anticipated, accretion in the cold branch is dominated by winds, with radial transport being negligible, whereas the hot branch is viscously dominated.

Compiling all results, we identify an empirical reference threshold for the hot branch accretion rate of
\begin{equation}
\dot{M}_{\mathrm{th}} \approx 2\times 10^{-6}\,R_{\mathrm{AU}}^{2}\,M_\odot\,\mathrm{yr}^{-1}.
\end{equation}
Once the system sustains a hot state, its total accretion rate should always exceed this threshold. This trend is naturally expected theoretically, as accretion rates smaller than a certain threshold cannot generate sufficient heating to sustain a hot state, though a quantitative estimate is less straightforward since the opacity also exhibits strong temperature dependence over this temperature range (see the estimate in Section~\ref{sec:failed:start}).

Importantly, while this threshold sets a lower limit for the hot branch, it does not act as an upper limit for the cold branch. In our simulations, the cold branch extends to extreme surface densities where gravitational instability is expected, yielding a wide range of accretion rates (the actual range can be broader than shown in Figure~\ref{fig:mdotvsr}, given the limited range of parameters---especially $\beta_m$---that we have explored). Consequently, the accretion rates of the two branches can overlap. For example, at $R=0.1\,\mathrm{AU}$, the hot branch run R0.1-S1-b4-LR yields a total accretion rate of $5.5\times 10^{-8}\,M_\odot\,\mathrm{yr}^{-1}$, which is comparable to the cold branch total accretion rate of $3.7\times 10^{-8}\,M_\odot\,\mathrm{yr}^{-1}$ from run R0.1-S3-b4-C.

Most notably, at $R\gtrsim 0.1$~AU, all hot branch accretion rates exceed $10^{-8}\,M_\odot\,\mathrm{yr}^{-1}$, often above $10^{-7}\,M_\odot\,\mathrm{yr}^{-1}$. We note that $10^{-8}\,M_\odot\,\mathrm{yr}^{-1}$ is the typical accretion rate for Class II disks, and $0.1$~AU is sufficiently close to the typical magnetospheric radius of $\sim 0.05$~AU for such accretion rates \citep[e.g.,][]{Hartmann2016}; this means that for Class II disks, the dead zone inner boundary extends almost all the way toward the star until the disk is truncated by the stellar magnetosphere. In other words, there is almost no room for an MRI-active innermost disk. In reality, with direct stellar illumination, the disk truncation region is expected to be warmer than $1500\,\mathrm{K}$, leading to dust sublimation \citep[e.g.,][]{Flock2016,CecilFlock2024}. This implies that disk truncation, dust sublimation, and the dead zone inner boundary would be squeezed into a very narrow region.

This expectation can be examined with the VLTI/GRAVITY survey of T Tauri stars \citep{GRAVITY2021}, which measured the K-band half-flux radii of the inner dusty disks for 17 nearby objects, together with their stellar luminosities and mass accretion rates. Because the sublimation radii in that work are computed from stellar irradiation alone, the comparison can be used to illustrate whether an individual disk may require additional heating. In our simulations, cold-branch disks lack turbulent heating, so their dust destruction front is set by stellar irradiation: consistent with this, four of the six weakest accretors ($\dot{M}_{\mathrm{acc}}\lesssim 10^{-8}\,M_\odot\,\mathrm{yr}^{-1}$) have half-flux radii consistent with, or only marginally above, their sublimation radii. Conversely, several strong accretors host rims beyond their sublimation radii (e.g., DG Tau, RU Lup, S CrA N, and AS 353), qualitatively as expected for hot-branch disks, where turbulent heating maintains midplane temperatures within or above the sublimation window and should push the dust destruction front outward; indeed, for S CrA N a dedicated follow-up study from the same survey proposed magnetospheric accretion as an important dust-heating mechanism \citep{Nowacki2024}.
While there are some exceptions, they may be reconciled by the fact that the cold branch can equally sustain high accretion rates.

\subsection{Implications on Accretion Variability}

Under pure effectively viscous-driven accretion, global models of thermal instability are expected to lead to hysteresis behavior, driving quasi-periodic cycles of high and low accretion states throughout disk evolution. Such cycles have been the leading theory for explaining episodic accretion in protoplanetary disks \citep{Latter2012,CecilFlock2024}, most notably FU Orionis outbursts (FUors). Although we have only conducted local simulations to map out the S-curve, we point out a few key differences from the standard theory that are likely to undermine the conventional understanding of the hysteresis cycle.

First, the cold branch is entirely dominated by wind-driven accretion, which is absent in conventional theory. As the rate of wind-driven accretion is mainly governed by the amount of net vertical magnetic flux threading the disk, magnetic flux transport is crucial in understanding the global consequence of the thermal instability. This issue is very subtle, as recent global simulations by \citet{Iwasaki2024} and \citet{Roberts2026} have found different results in terms of magnetic flux transport despite having similar simulation setups (with prescribed ionization transition but without radiation transport). \citet{Cecil2026} also show that the properties of the recurrent accretion bursts are sensitive to the prescribed magnetic field strength and configuration.

Second, the turning point of the cold branch requires additional physics, likely the gravitational instability (GI). Indeed, the joint action of the MRI and GI has been one of the leading models in explaining FUors \citep{Armitage2001,Zhu2009}. Moreover, the magnetically inactive cold branch can be subject to hydrodynamic instabilities \citep{LyraUmurhan2019,Klahr2026}, most notably the zombie vortex instability (ZVI), which is more applicable to the highly optically thick disk inner region \citep{Marcus2015}. Nevertheless, the level of turbulence resulting from the ZVI is still uncertain and requires very high-resolution simulations.

Nevertheless, given that the mismatch in accretion rates between the cold and hot branches is so great (up to two orders of magnitude), even with strong wind-driven accretion in the cold branch, it is possible that a modified hysteresis cycle still operates.

Our simulations also provide a quantitative framework for connecting the S-curve to the two eruptive classes. FU Orionis-type outbursts, typically associated with the Class 0/I phase, show quiescent accretion rates of $\sim 10^{-7}\,M_\odot\,\mathrm{yr}^{-1}$ and peak accretion rates of $\sim 10^{-4}\,M_\odot\,\mathrm{yr}^{-1}$ \citep{Audard2014,Fischer2023}. The quiescent rate lies within the range of our hot-branch runs (Table~\ref{tab:paras:hot}), implying that the inner disk likely sustains MRI turbulence through thermal ionization between episodes. The peak rate, however, exceeds the accretion rate of our fiducial hot-branch run by about two orders of magnitude,
which requires enhanced mass supply and hence surface density. This again points to the onset of the gravitational instability, as in the joint MRI and GI scenario \citep{Armitage2001,Zhu2009}, operating at the high-$\Sigma$ end of the hot branch where our S-curve lacks the right turning point. In this interpretation, FUor outbursts reflect an expansion of an already MRI-active region,
exhibiting hysteresis behavior over the thermal instability S-curve assisted by GI triggering.

EX Lupi-type objects (EXors) occupy a different regime. Their quiescent accretion rates, $\sim 10^{-10}$--$10^{-8}\,M_\odot\,\mathrm{yr}^{-1}$ \citep{Audard2014}, fall at or below the minimum of our hot branch: in quiescence, the inner disk must entirely reside on the cold branch and accrete through a laminar disk wind.
Their outburst peaks, a few $\times10^{-7}$--$10^{-6}\,M_\odot\,\mathrm{yr}^{-1}$ \citep{Audard2014}, fall well within our hot-branch range.
This implies that EXor outbursts correspond to the activation, rather than the expansion, of the MRI-active zone. The actual trigger of such outbursts, however, remains unclear.

\section{Summary and Discussion}\label{sec:summary}

In this work, we have presented the first local simulations of the inner protoplanetary disk that simultaneously incorporate self-consistent thermodynamic evolution (radiation transport), ionization chemistry (lookup table incorporating thermal ionization), and non-ideal MHD effects (Ohmic resistivity and ambipolar diffusion). Our simulations reproduce the standard laminar wind configuration when the temperature is below the threshold to trigger thermal ionization of alkali metals (cold state), but more importantly, we are able to achieve self-sustained MRI turbulence with midplane temperature $> 10^3\,\mathrm{K}$ to maintain thermal ionization (hot state). Our main findings are as follows:
\begin{itemize}
    \item We confirm the existence of thermal instability in the innermost disk. At a given surface density, we identify two stable equilibrium states, the hot state with sustained MRI turbulence and the cold laminar state. This is the consequence of a positive feedback among temperature, thermal ionization, and MRI activation.
    \item In the hot state, MRI-driven turbulence dominates angular momentum transport, outweighing the contribution of disk winds, whereas in the cold state, MHD wind is predominant in angular momentum transport.
    \item We map out the S-curve and identify the threshold surface density for sustaining the MRI (hot state), which roughly scales as $R^{1/2}$. On the other hand, the transition from the cold to the hot state is not identified, and likely requires additional physics such as gravitational instability.
    \item For MRI-sustained hot states, all measured accretion rates exceed $10^{-8}\,M_\odot\,\mathrm{yr}^{-1}$ and are typically of order $10^{-7}\,M_\odot\,\mathrm{yr}^{-1}$ or higher. This implies that thermal instability is likely restricted to the early stages of disk evolution. In later stages (the Class II phase) with lower accretion rates, the dead zone inner boundary is expected to ``collapse'' toward the dust sublimation or disk truncation radius.
\end{itemize}
Moreover, in the hot state with surface density near the threshold (i.e., interior to but near the dead zone inner boundary), we identify a vertical ``sandwich'' structure characterized by weak turbulence in the surface and strong turbulence in the midplane region, opposite to the classic structure of layered accretion \citep{Gammie1996}. This structure is due to enhanced ambipolar diffusion in the disk surface layer reaching $Am$ of order unity at reduced temperature, consistent with that found in models of disk thermal ionization (Zheng et al., in preparation).

Our results offer insights into the dynamics, structure, and evolution of the innermost region of the disk, with implications for episodic accretion and accretion variability. However, as local simulations, our model inherently neglects radial gas flows and disk evolution, radial radiation transport, and magnetic flux evolution, and cannot assess with fidelity the nature of the dead zone inner boundary transition. Global simulations that self-consistently couple ionization chemistry, non-ideal MHD effects, and radiation transport are essential to unravel the complex dynamics in this region. Moreover, we have ignored the Hall effect, which is found to be the dominant non-ideal MHD effect in the midplane region. We will next investigate its influence on the gas dynamics and its impact on thermal instability. In addition, we note that dust plays a fundamental role in this region as it couples with both non-ideal MHD diffusivities and opacity. Our non-ideal MHD diffusivities and opacity models were obtained separately with different assumptions of dust sizes. Future work would ideally incorporate the calculation of dust size evolution \citep[e.g.,][]{Lombart2024,Pfeil2024,Yang2026} under a turbulence level self-consistently determined from the simulations, together with opacity and diffusivity tables computed self-consistently from the dust size distribution (see initial efforts by \citealp{Flock2025}, \citealp{Cecil2026}, and \citealp{Kaufmann2026}). Interior to the DZIB, the interaction between the stellar magnetosphere and the inner disk has also been modeled in fully three-dimensional non-ideal MHD simulations, with accretion-fed, star-anchored magnetospheres driving Poynting-flux-dominated jets \citep{Tu2026}.

\begin{acknowledgments}
This work is supported by the National Natural Science Foundation of China under grant Nos. 12325304 and 12233004, and by the New Cornerstone Science Foundation.
\end{acknowledgments}

\software{Athena++ \citep{2020ApJS..249....4S} (with the M1 radiation transport module of \citealp{Wang}), numpy \citep{Harris2020}, matplotlib \citep{Hunter2007}}

\appendix

\section{The Full Results for the Simulations}\label{app:full}

\begin{figure*}[htbp!]
  \centering
  \includegraphics[width=\linewidth]{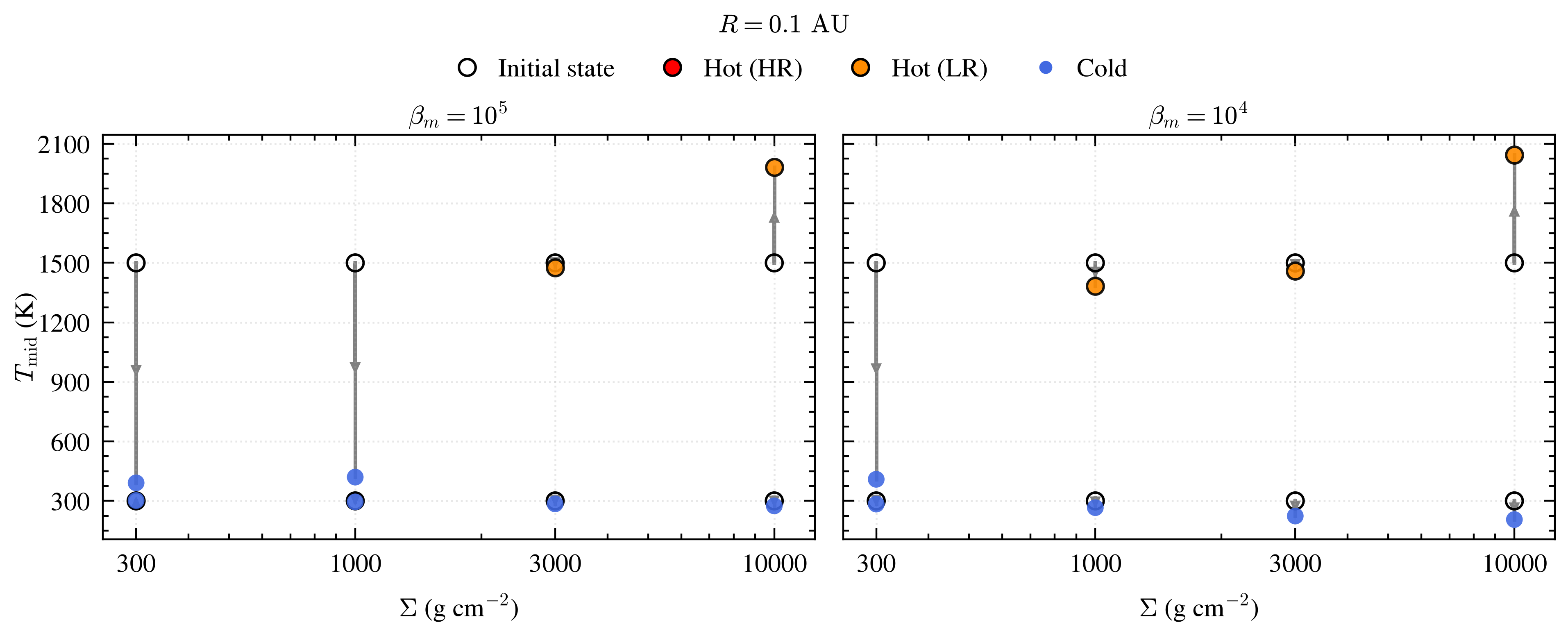}

  \includegraphics[width=\linewidth]{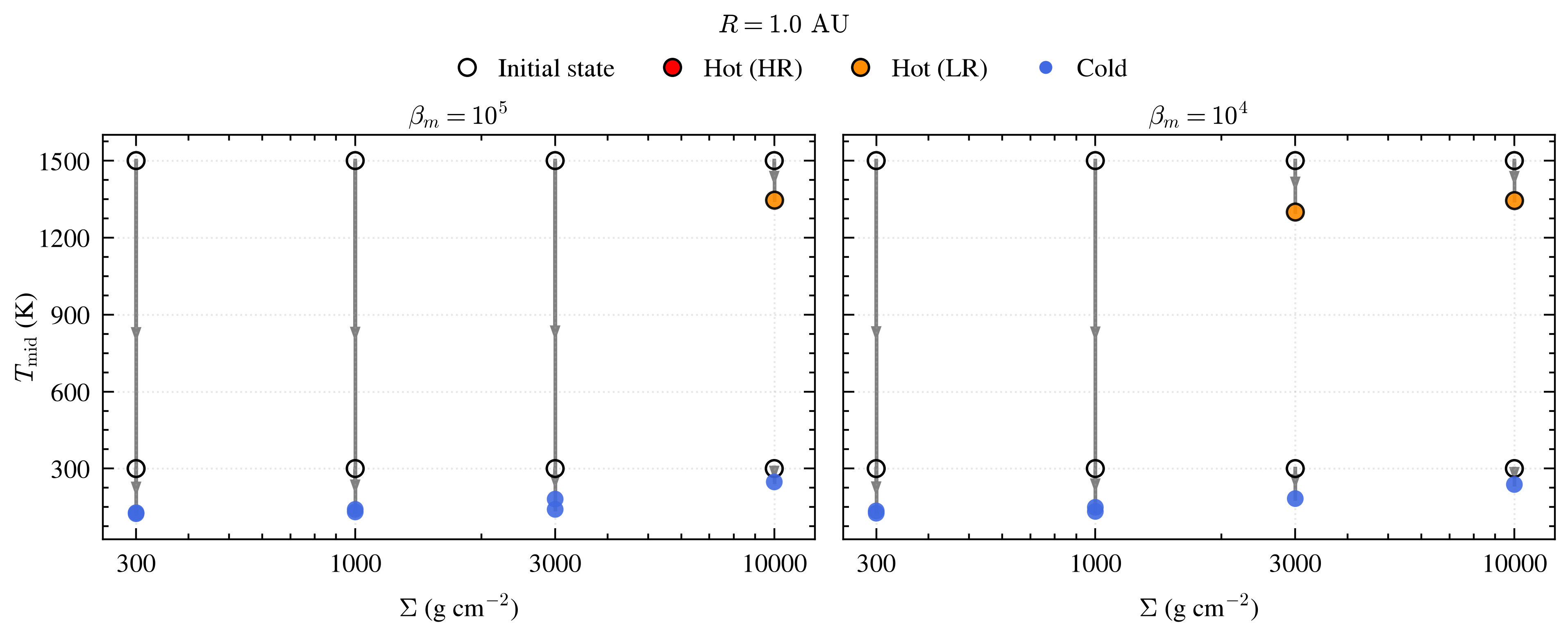}
  \caption{S-curves at $R=0.1\,\mathrm{AU}$ (upper panel) and $1.0\,\mathrm{AU}$ (lower panel); symbols and line conventions are the same as in Figure~\ref{fig:s0.3}.}
  \label{fig:s0.1}
\end{figure*}

In this appendix, we present the remaining S-curves at $R=0.1$ and $1.0\,\mathrm{AU}$ (Figure~\ref{fig:s0.1}), the results of the failed hot-start and cold-start runs (Tables~\ref{tab:paras:failed} and~\ref{tab:paras:cold}), and the resolution-convergence metrics (Table~\ref{tab:convergence}).

\begin{table*}[htb!]
    \centering
    \begin{tabular}{cccccccc}
    \hline
      & $T_{\mathrm{mid}}$ & $\overline{\alpha}_{\mathrm{Rey}}$ & $\overline{\alpha}_{\mathrm{Max}}$ & $\overline{\alpha}_{\mathrm{DW}}$ & $\sqrt{\left<\delta v^2\right>}/c_{s,\mathrm{mid}}$ & $\dot{M}_{\mathrm{acc}}^{\mathrm{vis}}$ & $\dot{M}_{\mathrm{acc}}^{\mathrm{DW}}$  \\
     Run & $(\mathrm{K})$ & $(\times 10^{-3})$ & $(\times 10^{-3})$ & $(\times 10^{-3})$ &  & $(M_\odot\,\mathrm{yr}^{-1})$ & $(M_\odot\,\mathrm{yr}^{-1})$  \\
    \hline
    R0.3-S1-b5-HR* &  $231$ & $0.003$ & $0.22$ & $5.0$ & $0.071$ & $3.7 \times 10^{-10}$ & $1.6 \times 10^{-8}$  \\
    \hline
    R0.3-S1-b5-LR &  $236$ & $0.009$ & $0.24$ & $5.2$ & $0.059$ & $3.9 \times 10^{-10}$ & $1.6 \times 10^{-8}$  \\
    \hline
    R0.3-S0.3-b5-LR &  $230$ & $0.008$ & $0.70$ & $17$ & $0.043$ & $1.8 \times 10^{-10}$ & $8.6 \times 10^{-9}$  \\
    \hline
    R0.3-S0.3-b4-LR &  $249$ & $0.28$ & $7.4$ & $64$ & $0.063$ & $2.0 \times 10^{-9}$ & $3.3 \times 10^{-8}$  \\
    \hline
    R0.1-S1-b5-LR &  $420$ & $0.014$ & $0.20$ & $6.4$ & $0.044$ & $1.0 \times 10^{-10}$ & $6.0 \times 10^{-9}$  \\
    \hline
    R0.1-S0.3-b5-LR &  $391$ & $0.018$ & $0.81$ & $18$ & $0.061$ & $6.8 \times 10^{-11}$ & $2.9 \times 10^{-9}$  \\
    \hline
    R0.1-S0.3-b4-LR &  $409$ & $0.099$ & $8.1$ & $81$ & $0.070$ & $6.5 \times 10^{-10}$ & $1.3 \times 10^{-8}$  \\
    \hline
    R1.0-S3-b5-LR &  $141$ & $0.003$ & $0.29$ & $2.1$ & $0.056$ & $8.4 \times 10^{-9}$ & $1.2 \times 10^{-7}$  \\
    \hline
    R1.0-S1-b5-LR &  $131$ & $<0.001$ & $0.56$ & $5.4$ & $0.063$ & $2.9 \times 10^{-9}$ & $5.6 \times 10^{-8}$  \\
    \hline
    R1.0-S0.3-b5-LR &  $128$ & $0.003$ & $1.0$ & $16$ & $0.067$ & $8.5 \times 10^{-10}$ & $2.7 \times 10^{-8}$  \\
    \hline
    R1.0-S1-b4-LR &  $133$ & $0.11$ & $11$ & $30$ & $0.37$ & $5.5 \times 10^{-8}$ & $2.9 \times 10^{-7}$  \\
    \hline
    R1.0-S0.3-b4-LR &  $135$ & $0.014$ & $12$ & $73$ & $0.22$ & $9.4 \times 10^{-9}$ & $1.1 \times 10^{-7}$  \\
    \hline
    \end{tabular}
    \caption{Summary of failed hot-start runs. Naming convention and general parameters are the same as Table~\ref{tab:paras:hot}, except the domain height for the HR run (marked with *) is $9H_0$ instead of $12H_0$. Unlike the hot branch, $T_{\mathrm{mid}}$ here represents the minimum value within $\pm 2H_0$; the three $\alpha$ parameters are measured between the FUV ionization fronts.}
    \label{tab:paras:failed}
\end{table*}

\begin{table*}[htb!]
    \centering
    \begin{tabular}{cccccccc}
    \hline
      & $T_{\mathrm{mid}}$ & $\overline{\alpha}_{\mathrm{Rey}}$ & $\overline{\alpha}_{\mathrm{Max}}$ & $\overline{\alpha}_{\mathrm{DW}}$ & $\sqrt{\left<\delta v^2\right>}/c_{s,\mathrm{mid}}$ & $\dot{M}_{\mathrm{acc}}^{\mathrm{vis}}$ & $\dot{M}_{\mathrm{acc}}^{\mathrm{DW}}$  \\
     Run & $(\mathrm{K})$ & $(\times 10^{-3})$ & $(\times 10^{-3})$ & $(\times 10^{-3})$ &  & $(M_\odot\,\mathrm{yr}^{-1})$ & $(M_\odot\,\mathrm{yr}^{-1})$  \\
    \hline
    R0.3-S10-b5-C &  $280$ & $0.008$ & $0.32$ & $2.3$ & $0.0003$ & $2.8 \times 10^{-9}$ & $4.0 \times 10^{-8}$  \\
    \hline
    R0.3-S3-b5-C &  $256$ & $0.004$ & $0.34$ & $3.7$ & $0.0009$ & $8.8 \times 10^{-10}$ & $1.9 \times 10^{-8}$  \\
    \hline
    R0.3-S1-b5-C &  $235$ & $<0.001$ & $0.35$ & $5.7$ & $0.0003$ & $2.8 \times 10^{-10}$ & $9.4 \times 10^{-9}$  \\
    \hline
    R0.3-S0.3-b5-C &  $228$ & $<0.001$ & $0.36$ & $10$ & $0.002$ & $7.9 \times 10^{-11}$ & $4.5 \times 10^{-9}$  \\
    \hline
    R0.3-S10-b4-C &  $250$ & $0.096$ & $2.3$ & $11$ & $0.0003$ & $2.0 \times 10^{-8}$ & $1.9 \times 10^{-7}$  \\
    \hline
    R0.3-S3-b4-C &  $264$ & $0.10$ & $2.7$ & $17$ & $0.003$ & $6.8 \times 10^{-9}$ & $8.1 \times 10^{-8}$  \\
    \hline
    R0.3-S1-b4-C &  $253$ & $0.086$ & $3.1$ & $25$ & $0.003$ & $2.4 \times 10^{-9}$ & $3.9 \times 10^{-8}$  \\
    \hline
    R0.3-S0.3-b4-C &  $230$ & $0.040$ & $3.5$ & $45$ & $0.003$ & $7.2 \times 10^{-10}$ & $1.8 \times 10^{-8}$  \\
    \hline
    R0.1-S10-b5-C &  $275$ & $0.008$ & $0.48$ & $5.0$ & $0.0005$ & $8.1 \times 10^{-10}$ & $1.6 \times 10^{-8}$  \\
    \hline
    R0.1-S3-b5-C &  $285$ & $0.004$ & $0.52$ & $7.2$ & $0.0005$ & $2.6 \times 10^{-10}$ & $7.2 \times 10^{-9}$  \\
    \hline
    R0.1-S1-b5-C &  $295$ & $0.001$ & $0.50$ & $10$ & $0.0007$ & $8.3 \times 10^{-11}$ & $3.5 \times 10^{-9}$  \\
    \hline
    R0.1-S0.3-b5-C &  $302$ & $<0.001$ & $0.42$ & $15$ & $0.001$ & $2.2 \times 10^{-11}$ & $1.6 \times 10^{-9}$  \\
    \hline
    R0.1-S10-b4-C &  $206$ & $0.12$ & $3.6$ & $30$ & $0.001$ & $5.6 \times 10^{-9}$ & $9.0 \times 10^{-8}$  \\
    \hline
    R0.1-S3-b4-C &  $224$ & $0.10$ & $4.2$ & $39$ & $0.002$ & $1.9 \times 10^{-9}$ & $3.5 \times 10^{-8}$  \\
    \hline
    R0.1-S1-b4-C &  $266$ & $0.084$ & $4.5$ & $51$ & $0.003$ & $7.0 \times 10^{-10}$ & $1.5 \times 10^{-8}$  \\
    \hline
    R0.1-S0.3-b4-C &  $284$ & $0.041$ & $4.4$ & $71$ & $0.0003$ & $2.1 \times 10^{-10}$ & $6.7 \times 10^{-9}$  \\
    \hline
    R1.0-S10-b5-C &  $248$ & $0.008$ & $0.26$ & $1.2$ & $0.0006$ & $1.4 \times 10^{-8}$ & $1.2 \times 10^{-7}$  \\
    \hline
    R1.0-S3-b5-C &  $181$ & $0.002$ & $0.29$ & $2.0$ & $0.001$ & $4.3 \times 10^{-9}$ & $5.8 \times 10^{-8}$  \\
    \hline
    R1.0-S1-b5-C &  $141$ & $<0.001$ & $0.33$ & $3.5$ & $0.003$ & $1.4 \times 10^{-9}$ & $3.0 \times 10^{-8}$  \\
    \hline
    R1.0-S0.3-b5-C &  $124$ & $0.003$ & $0.48$ & $8.5$ & $0.006$ & $4.0 \times 10^{-10}$ & $1.4 \times 10^{-8}$  \\
    \hline
    R1.0-S10-b4-C &  $238$ & $0.18$ & $2.1$ & $5.4$ & $0.001$ & $1.2 \times 10^{-7}$ & $5.5 \times 10^{-7}$  \\
    \hline
    R1.0-S3-b4-C &  $183$ & $0.14$ & $2.5$ & $8.6$ & $0.010$ & $3.8 \times 10^{-8}$ & $2.5 \times 10^{-7}$  \\
    \hline
    R1.0-S1-b4-C &  $149$ & $0.28$ & $2.6$ & $13$ & $0.014$ & $1.2 \times 10^{-8}$ & $1.1 \times 10^{-7}$  \\
    \hline
    R1.0-S0.3-b4-C &  $126$ & $0.035$ & $4.7$ & $36$ & $0.011$ & $3.7 \times 10^{-9}$ & $5.7 \times 10^{-8}$  \\
    \hline
    \end{tabular}
    \caption{Summary of cold start runs. Naming convention follows Table~\ref{tab:paras:hot} but with suffix ``C'' and $\beta_m$ indices 4 and 5 corresponding to $\beta_m=4{,}472.1$ and $\beta_m=44{,}721$, respectively. Runs have a reduced horizontal domain of $0.2H_0 \times 0.4H_0 \times 12H_0$ with resolution $30/H_0 \times 15/H_0 \times 30/H_0$. Initial temperature is $T_0=300\,\mathrm{K}$. Here $T_{\mathrm{mid}}$ is the minimum value within $\pm 2H_0$; the three $\alpha$ parameters are measured between the FUV ionization fronts.}
    \label{tab:paras:cold}
\end{table*}

\section{The Shearing-Periodic Boundary Condition of Radiation}
\label{sec:bcsr}
The shearing boundary condition of \citet{HGB1995} cannot be applied to radiation directly, as the radiation flux is also a kind of ``momentum''; thus, what needs further description is the boundary condition for radiation. The basic idea is that, if we map the radiation energy and flux to a comoving frame with the shearing velocity profile, the boundary condition should be a periodic boundary condition. We denote the domain as $[L_x^-,L_x^+]\times[L_y^-,L_y^+]\times[L_z^-,L_z^+]$. At each timestep, variables at the radial boundaries are copied and shifted according to the standard shearing-periodic boundary condition (quantities copied from the opposite boundary are denoted with a tilde):
\begin{equation}
\left\{
    \begin{aligned}
        \tilde E_r(L_x^\pm,y,z) &= E_r(L_x^\mp,y\pm q\Omega_{\mathrm{K}}(L_x^+-L_x^-)t, z), \\
        \tilde{\boldsymbol{F}}_r(L_x^\pm,y,z) &= \boldsymbol{F}_r(L_x^\mp,y\pm q\Omega_{\mathrm{K}}(L_x^+-L_x^-)t, z), \\
        \tilde{\mathbb P}_r(L_x^\pm,y,z) &= \mathbb P_r(L_x^\mp,y\pm q\Omega_{\mathrm{K}}(L_x^+-L_x^-)t, z).
    \end{aligned}
\right.
\end{equation}
before being subjected to a Lorentz transformation to account for the difference in gas velocity due to the shear:
\begin{equation}\label{equ:RLT}
\left\{
    \begin{aligned}
        E_r(L_x^\pm,y,z) &= \Gamma_{\mathrm{sh}}^2 \left(\tilde E_r\mp2\beta_{\mathrm{sh}}{\tilde F_r^y}/{c}+ \tilde P_r^{yy}\beta_{\mathrm{sh}}^2\right), \\
        F_r^y(L_x^\pm,y,z) &= c\Gamma_{\mathrm{sh}}^2 \left(\left(1+\beta_{\mathrm{sh}}^2\right){\tilde F_r^y}/{c}\mp \tilde P_r^{yy}\beta_{\mathrm{sh}}\mp \tilde E_r\beta_{\mathrm{sh}}\right), \\
        F_r^i(L_x^\pm,y,z) &= c\Gamma_{\mathrm{sh}} \left({\tilde F_r^i}/{c}\mp\beta_{\mathrm{sh}} \tilde P_r^{yi}\right), \\
         P_r^{yi}(L_x^\pm,y,z) &= \Gamma_{\mathrm{sh}} \left( \tilde P_r^{yi}\mp{\tilde F_r^i}/{c}\beta_{\mathrm{sh}}\right), \\
        P_r^{yy}(L_x^\pm,y,z) &= \Gamma_{\mathrm{sh}}^2 \left( \tilde P_r^{yy}\mp2\beta_{\mathrm{sh}}{\tilde F_r^y}/{c}+\tilde E_r\beta_{\mathrm{sh}}^2\right), \\
        P_r^{ij}(L_x^\pm,y,z) &= \tilde P_r^{ij},
    \end{aligned}
\right.
\end{equation}
where the superscripts $i,j\in \left\lbrace x,z\right\rbrace$ denote the components in the corresponding direction, $\Gamma(\beta) = {1}/{\sqrt{1-\beta^2}}$ is the Lorentz factor, and
\begin{equation}
    \Gamma_{\mathrm{sh}}\coloneqq\Gamma(\beta_{\mathrm{sh}}),\quad \beta_{\mathrm{sh}} = \frac{{q\Omega_{\mathrm{K}}}\left(L_x^+-L_x^-\right)/{c}}{1+{q^2\Omega_{\mathrm{K}}^2}L_x^+L_x^-/{c^2}}
\end{equation}
with $\beta_{\mathrm{sh}}$ the dimensionless shear velocity between the inner and outer radial boundaries and $\Gamma_{\mathrm{sh}}$ the corresponding Lorentz factor.

Equation~\eqref{equ:RLT} is in fact the Lorentz transformation for radiation:
\begin{equation}
    \mathcal{R}_{\alpha\iota}'={\mathcal L_{\alpha}}^{\zeta}{\mathcal L_{\iota}}^{\delta}\mathcal{R}_{\zeta\delta},
\end{equation}
where
\begin{equation}
    \mathcal{R}_{\zeta\delta}\coloneqq\begin{pmatrix}
        E_r & {\boldsymbol{F}_r^{\top}}/{c} \\ {\boldsymbol{F}_r}/{c} &\mathbb{P}_r
    \end{pmatrix}
\end{equation}
is the energy-momentum tensor of radiation and
\begin{equation}
    {\mathcal L_{\alpha}}^{\zeta}\coloneqq\begin{pmatrix}
        \Gamma(\beta) \quad&& -\Gamma(\beta)\boldsymbol{\beta}^{\top} \\ -\Gamma(\beta)\boldsymbol{\beta} &&\mathbb{I}+(\Gamma(\beta)-1){\boldsymbol{\beta}\boldsymbol{\beta}}/{\beta^2}
    \end{pmatrix}
\end{equation}
is the Lorentz transformation tensor, where $\boldsymbol{\beta}\coloneqq{\boldsymbol{u}}/{c}$ and $\beta\coloneqq\lvert\boldsymbol\beta\rvert$.

\section{The Shearing-Box Energy Budget}\label{app:energy}

The internal energy equation used in Section~\ref{sec:diagn} follows from the total energy equation (Equation~\ref{equ:energy}) by subtracting the kinetic and magnetic energy equations. Contracting the momentum equation (Equation~\ref{equ:mom}) with $\boldsymbol{u}$ gives the kinetic energy equation
\begin{equation}
\partial_t\left(\frac{1}{2}\rho u^2\right) + \nabla\cdot\left[\left(\frac{1}{2}\rho u^2+P\right)\boldsymbol{u} - \mathbb{T}_M\cdot\boldsymbol{u}\right] = P\,\nabla\cdot\boldsymbol{u} - \mathbb{T}_M:\nabla\boldsymbol{u} + 2q\Omega_{\mathrm{K}}^2 x\,\rho u_x - \Omega_{\mathrm{K}}^2 z\,\rho u_z + \boldsymbol{u}\cdot\boldsymbol{G},
\end{equation}
where $\mathbb{T}_M\equiv\boldsymbol{B}\boldsymbol{B}-(B^2/2)\mathbb{I}$ is the Maxwell stress tensor and $\boldsymbol{G}$ is the radiation force per unit volume. Poynting's theorem applied to the induction equation (Equation~\ref{equ:ind}) gives the magnetic energy equation
\begin{equation}
\partial_t\left(\frac{B^2}{2}\right) + \nabla\cdot\left(\frac{B^2}{2}\boldsymbol{u} + \boldsymbol{S}\right) = \mathbb{T}_M:\nabla\boldsymbol{u} - q_{\mathrm{Joule}},
\end{equation}
where $\boldsymbol{S}\equiv\boldsymbol{E}'\times\boldsymbol{B}$ is the non-ideal Poynting flux and $q_{\mathrm{Joule}}=\boldsymbol{J}\cdot\boldsymbol{E}'$ is the Joule heating. Subtracting these from Equation~\eqref{equ:energy} gives the exact gas internal energy equation
\begin{equation}
\partial_t E_g + \nabla\cdot(E_g\boldsymbol{u}) = -P\,\nabla\cdot\boldsymbol{u} + q_{\mathrm{irr}} + q_{\mathrm{Joule}} + cG^0 - \boldsymbol{u}\cdot\boldsymbol{G}.\label{eq:internal_energy}
\end{equation}
Notably, it contains no stress terms: the Reynolds and Maxwell stresses do work on the kinetic energy of the turbulence, not directly on the internal energy.

Averaging Equation~\eqref{eq:internal_energy} horizontally and in time in the statistically steady state, using the radiation energy equation (Equation~\ref{equ:radE}) to eliminate $\overline{\left<cG^0\right>}$, and neglecting the radiation-force work (negligible; Section~\ref{sec:diagn}), we obtain
\begin{equation}
\partial_z\,\overline{\left<E_g u_z\right>} + \overline{\left<P\,\nabla\cdot\boldsymbol{u}\right>} + \partial_z\,\overline{\left<F_{r,z}\right>} = \overline{q_{\mathrm{turb}}} + \overline{q_{\mathrm{irr}}} + \overline{q_{\mathrm{Joule}}},
\end{equation}
where $q_{\mathrm{turb}}$ is the residual heating. This is Equation~\eqref{eq:energy_balance_simplified} in the main text.

The tidal work term $2q\Omega_{\mathrm{K}}^2x\,\rho u_x$ of Equation~\eqref{equ:energy} is a work term on the kinetic energy, not a direct heating term, and it cancels in the subtraction above. In the statistically steady state it equals the work done by the total stress against the background shear, $(3/2)\,\Omega_{\mathrm{K}}T_{r\varphi}$ per unit volume \citep{HGB1995}, where $T_{r\varphi}$ is defined in Equation~\eqref{eq:angular_momentum_stress}; this energy is injected into turbulent kinetic and magnetic energy and dissipated into internal energy through microscopic (in simulations, grid-scale) processes, and it is this dissipated energy that the residual $\overline{q_{\mathrm{turb}}}$ diagnoses.

\bibliography{references}
\bibliographystyle{aasjournalv7.1}

\end{CJK*}
\end{document}